\documentclass[a4paper,fleqn]{cas-dc}

\usepackage[numbers,sort&compress]{natbib}
\def\tsc#1{\csdef{#1}{\textsc{\lowercase{#1}}\xspace}}
\tsc{WGM}
\tsc{QE}
\usepackage{bm}
\usepackage{acro}
\usepackage{algorithmic}
\usepackage[ruled,vlined,linesnumbered]{algorithm2e}
\SetAlgoCaptionSeparator{ } 
\usepackage[caption=false,font=footnotesize]{subfig}
\usepackage{url}
\usepackage{soul}

\renewcommand{\hl}[1]{#1}
\usepackage{multirow}

\DeclareAcronym{DER}{
    short = DER,
    long = distributed energy resource,
    first-style = long-short
}

\DeclareAcronym{EDS}{
    short = EDS,
    long = electrical distribution system,
    first-style = long-short
}

\DeclareAcronym{RES}{
    short = RES,
    long = renewable energy sources,
    first-style = long-short
}

\DeclareAcronym{EVs}{
    short = EVs,
    long = electric vehicles,
    first-style = long-short
}

\DeclareAcronym{PV}{
    short = PV,
    long = photovoltaics,
    first-style = long-short
}

\DeclareAcronym{ESS}{
    short = ESS,
    long = energy storage systems,
    first-style = long-short
}

\DeclareAcronym{ESP}{
    short = ESP,
    long = energy storage providers,
    first-style = long-short
}

\DeclareAcronym{TEM}{
    short = TEM,
    long = transactive energy market,
    first-style = long-short
}

\DeclareAcronym{P2P}{
    short = P2P,
    long = peer-to-peer,
    first-style = long-short
}

\DeclareAcronym{LME}{
    short = LME,
    long = locational marginal emission,
    first-style = long-short
}

\DeclareAcronym{DLME}{
    short = DLME,
    long = distribution locational marginal emission,
    first-style = long-short
}

\DeclareAcronym{TLME}{
    short = TLME,
    long = transactive locational marginal emission,
    first-style = long-short
}

\DeclareAcronym{LMP}{
    short = LMP,
    long = locational marginal price,
    first-style = long-short
}

\DeclareAcronym{DLMP}{
    short = DLMP,
    long = distribution locational marginal price,
    first-style = long-short
}

\DeclareAcronym{CDLMP}{
    short = CDLMP,
    long = carbon-aware distribution locational marginal pricing,
    first-style = long-short
}

\DeclareAcronym{VPPs}{
    short = VPPs,
    long = virtual power plants,
    first-style = long-short
}

\DeclareAcronym{DSO}{
    short = DSO,
    long = distribution system operator,
    first-style = long-short
}

\DeclareAcronym{ISO}{
    short = ISO,
    long = independent system operator,
    first-style = long-short
}

\DeclareAcronym{OPF}{
    short = OPF,
    long = optimal power flow,
    first-style = long-short
}

\DeclareAcronym{AC-OPF}{
    short = AC-OPF,
    long = alternating current optimal power flow,
    first-style = long-short
}

\DeclareAcronym{TIER}{
    short = TIER,
    long = technology innovation and emissions reduction,
    first-style = long-short
}

\DeclareAcronym{FPPs}{
    short = FPPs,
    long = federated power plants,
    first-style = long-short
}

\DeclareAcronym{SR-MEF}{
    short = SR-MEF,
    long = short-run marginal emissions factors,
    first-style = long-short
}

\DeclareAcronym{AEF}{
    short = AEF,
    long = average emissions factors,
    first-style = long-short
}

\DeclareAcronym{CHP}{
    short = CHP,
    long = combined heat and power,
    first-style = long-short
}

\DeclareAcronym{SOCP}{
    short = SOCP,
    long = second-order cone programming,
    first-style = long-short
}

\DeclareAcronym{V2G}{
    short = V2G,
    long = vehicle-to-grid,
    first-style = long-short
}

\DeclareAcronym{GenCos}{
    short = GenCos,
    long = generation companies,
    first-style = long-short
}

\DeclareAcronym{EPCs}{
    short = EPCs,
    long = emission performance credits,
    first-style = long-short
}

\DeclareAcronym{DGs}{
    short = DGs,
    long = distributed generations,
    first-style = long-short
}

\DeclareAcronym{DSM}{
    short = DSM,
    long = demand-side management,
    first-style = long-short
}

\DeclareAcronym{EMS}{
    short = EMS,
    long = energy management system,
    first-style = long-short
}

\DeclareAcronym{MILP}{
    short = MILP,
    long = mixed-integer linear programming,
    first-style = long-short
}

\DeclareAcronym{BTM}{
    short = BTM,
    long = behind-the-meter,
    first-style = long-short
}

\DeclareAcronym{ADNs}{
    short = ADNs,
    long = active distribution networks,
    first-style = long-short
}

\DeclareAcronym{ADMM}{
    short = ADMM,
    long = alternating direction method of multipliers,
    first-style = long-short
}

\DeclareAcronym{MEI}{
    short = MEI,
    long = marginal emission intensity,
    first-style = long-short
}

\DeclareAcronym{CEF}{
    short = CEF,
    long = carbon emission flow,
    first-style = long-short
}

\DeclareAcronym{NUCs}{
    short = NUCs,
    long = network usage charges,
    first-style = long-short
}

\DeclareAcronym{OM}{
    short = O\&M,
    long = operation and maintenance,
    first-style = long-short
}

\DeclareAcronym{GT}{
    short = GT,
    long = gas turbine,
    first-style = long-short
}

\DeclareAcronym{SOS2}{
    short = SOS2,
    long = special-ordered set of type 2,
    first-style = long-short
}

\DeclareAcronym{KKT}{
    short = KKT,
    long = Karush-Kuhn-Tucker,
    first-style = long-short
}

\DeclareAcronym{AEI}{
    short = AEI,
    long = average emission intensity,
    first-style = long-short
}

\DeclareAcronym{DRL}{
    short = DRL,
    long = deep reinforcement learning,
    first-style = long-short
}

\DeclareAcronym{NAE}{
    short = NAE,
    long = normalized absolute error,
    first-style = long-short
}

\DeclareAcronym{LightGBM}{
    short = LightGBM,
    long = light gradient boosting machine,
    first-style = long-short
}

\DeclareAcronym{MLP}{
    short = MLP,
    long = multi-layer perceptron,
    first-style = long-short
}

\DeclareAcronym{MAE}{
    short = MAE,
    long = mean absolute error,
    first-style = long-short
}

\DeclareAcronym{RMSE}{
    short = RMSE,
    long = root mean square error,
    first-style = long-short
}

\DeclareAcronym{MAPE}{
    short = MAPE,
    long = mean absolute percentage error,
    first-style = long-short
}

\DeclareAcronym{sMAPE}{
    short = sMAPE,
    long = symmetric mean absolute percentage error,
    first-style = long-short
}

\DeclareAcronym{SOC}{
    short = SOC,
    long = state-of-charge,
    first-style = long-short
}

\begin{document}
\let\WriteBookmarks\relax
\def\floatpagepagefraction{1}
\def\textpagefraction{.001}

\shorttitle{}    

\shortauthors{V. Hakimian et al.}  

\title [mode = title]{Data-driven Integration of Grid Marginal Emission Intensity into Distribution-level Transactive Markets}  




\author[1]{Vahid Hakimian}[orcid=0000-0001-8353-2560]

% \cormark[1]

\fnmark[1]

% \ead{vahid.hakimian@ucalgary.ca}

% \ead[url]{https://vahidhakimian.github.io/}

\credit{Conceptualization, Methodology, Software, Validation, Formal analysis, Investigation, Data curation, Visualization, Writing -- original draft, Writing -- review and editing}

\affiliation[1]{organization={Department of Electrical and Software Engineering, University of Calgary},
            addressline={2500 University Drive NW}, 
            city={Calgary},
%          citysep={}, % Uncomment if no comma needed between city and postcode
            postcode={T2N 1N4}, 
            state={Alberta},
            country={Canada}}

\author[1]{Haotian Yao}[orcid=0000-0003-4674-1552]

% Footnote of the second author
\fnmark[1]

% Email id of the second author
% \ead{haotian.yao@ucalgary.ca}


\credit{Conceptualization, Methodology, Software, Validation, Formal analysis, Investigation, Data curation, Visualization, Writing -- original draft, Writing -- review and editing}

% % Address/affiliation
% \affiliation[2]{organization={},
% %          citysep={}, % Uncomment if no comma needed between city and postcode

\author[1]{Mostafa Farrokhabadi}[orcid=0000-0003-1306-4700]

\cormark[1]

% Email id of the third author
\ead{mostafa.farrokhabadi@ucalgary.ca}

% URL of the third author
%\ead[url]{https://mfarrokhabadi.github.io/}

\credit{Conceptualization, Methodology, Supervision, Writing -- review and editing}

\author[1]{Hamidreza Zareipour}[orcid=0000-0003-2889-0386]

% Email id of the fourth author
% \ead{hzareipo@ucalgary.ca}

% URL of the fourth author
%\ead[url]{https://gridforesight.ca/}

\credit{Supervision, Writing -- review and editing}

\cortext[1]{Corresponding author}

\fntext[1]{These authors contributed equally to this work.}


\begin{abstract}
This paper proposes a transactive energy market (TEM) that explicitly monetizes and integrates the impact of upper grid marginal emission intensity into the distributed energy resources (DERs) peer trading, thus providing further incentives for emission-friendly operation at the distribution systems level. The resulting framework is supported by a data-driven distribution locational marginal emission (DLME) model, enabling prosumers to estimate the emission outcomes of bilateral trades in real-time. Based on this model, three tractable ex-ante emission assessment methods are developed to quantify marginal or total emissions locally without requiring iterative utility coordination. Case studies demonstrate the effectiveness of the proposed framework in \hl{accountable emission reductions, with cost improvements that depend on the carbon price relative to the supplied cost of energy}, while significantly reducing the computational burden compared to iterative alternatives.
\end{abstract}


% % Research highlights
% \begin{highlights}
% \item Upper grid marginal emission intensity is priced into a distribution-level TEM.
% \item Data-driven DLME with pointwise, trade-integrated, and system-integrated assessments.
% \item Real-time carbon-aware trading without iterative coordination with the DSO.
% % \item Tangible emission reduction with cost gains tied to carbon price versus energy cost.
% \end{highlights}

%\nocite{*}

% Keywords

\maketitle

% Main text
\section{Introduction}\label{sec:intro}

Despite significant theoretical advancement in \ac{DER} management \cite{Molzahn20172941, Lopes20071189, Eftekharnejad2013893}, real-world implementation of such frameworks has been scarce. Among the reasons, this can be attributed to complex methodologies that struggle to generate justifiable financial value within the existing market frameworks for electrical distribution system stakeholders, including operators, the private sector, and prosumers \cite{Adham20251980, ieso2022derpotential}. Despite the considerable flexibility offered by \ac{DER}s, inadequate market mechanisms for \ac{DER}-penetrated systems have resulted in suboptimal operation of the system. In this context, there is an opportunity for innovation that fuses technical novelty with tangible economic gain for all stakeholders. Among these, approaches that integrate the impact of \ac{DER} operation on system emissions have gained considerable attention in recent years.

Several studies have examined emission-aware operation of electrical distribution systems. Most approaches rely on dispatch-based centralized frameworks \cite{zhang2023dynamic,liu2025stochastic, yang2023low, wu2024research, chen2023deep, hosseinnia2020optimal, Lee2025}, in which emissions are incorporated jointly with operating costs in the objective function \cite{liu2025stochastic, yang2023low, wu2024research, chen2023deep, hosseinnia2020optimal} or by imposing emission cap or peak constraints \cite{Lee2025}. The former relies on arbitrary coefficients with limited economic interpretation and may therefore miss the opportunity to effectively utilize emission reductions for incentivizing stakeholders. The latter decouples emission considerations from operational cost minimization, which may result in suboptimal dispatch outcomes. Moreover, they both require full access to private cost functions, \ac{DER} states, and operational constraints, raising privacy and scalability concerns as prosumer participation increases. In addition to dispatch-based mechanisms, some prior art have proposed centralized market-based works, where emission objectives are enforced at the system level through explicit markets \cite{asrari2022market, Shi2024795}. For example, in \cite{asrari2022market}, a market-based operational framework is developed in which the \ac{DSO} coordinates economic dispatch, voltage improvement, and renewable uncertainty, while emission reduction is incentivized through a green bank agent that provides rewards for clean energy. The focus of these works is more on the market layer than the operation one, and hence, they may inadequately align system-level decisions with local operational incentives and constraints, and exhibit limited responsiveness to local and real-time conditions. Moreover, although they partially preserve participant privacy by relying on price-quantity bids, they can still implicitly reveal sensitive participant information. Note that this literature review does not discuss centralized day-ahead optimization \cite{Chen2025, guo2025dynamic, jia2024low} as these fall outside the scope of this paper.

In view of the abovementioned limitations, a few studies have explored the distributed operation of distribution systems, where local agents make decisions independently but coordination is achieved through centrally computed prices, signals, or coordination variables \cite{zhang2024two, Ye2025, Zhang20241528}. It further improves scalability, preserves local privacy, and enhances responsiveness to local operating conditions. However, these approaches typically rely on a coordinating entity to enforce system-level objectives, including emission constraints, and do not allow agents to engage in direct trading or negotiation. Emission coordination relies on compliance with externally imposed signals rather than market-driven economic interactions among agents, so emission objectives are not endogenously reflected in incentives, resulting in limited incentive alignment and reduced market expressiveness. Addressing these limitations requires holistic coordination among diverse stakeholders, for which \ac{TEM} provides a natural and enabling platform by supporting distributed decision-making coupled with direct, price-based interactions. Compared to centralized frameworks, \ac{TEM} enhances scalability, preserves participant privacy, and improves responsiveness to local and real-time conditions. At the same time, \ac{TEM} shares the advantages of distributed approaches while further enabling direct economic interactions that endogenously align system-level emission objectives with local incentives.

The GridWise Architecture Council at Pacific Northwest National Laboratory (PNNL) defines \ac{TEM} as a set of mechanisms that use economic-based instruments to incentivize the dynamic balance between generation and consumption while satisfying operational constraints \cite{melton2019gridwise}. The term \textit{transactive} reflects that system decisions are driven by a value and are often formulated as economic transactions \cite{hammerstrom2009standardization}. \ac{TEM} frameworks differentiate from other optimal \ac{DER} management approaches through a combination of unique features, including distributed and \ac{P2P} control. \ac{TEM} supports diverse applications such as co-optimizing economic and environmental objectives \cite{Althaher2022102019, Zou20231599}. Recent studies have leveraged advances in optimization, game theory, and auction theory to improve the performance of \ac{TEM}, enhancing privacy, autonomy, transparency, and operational efficiency \cite{Morstyn20191, Zou20231599, Tushar201910}. Several studies have incorporated emission considerations into \ac{TEM}. For example, a carbon-aware joint energy and reserve trading market for prosumers is proposed in \cite{Song202424467}, where emission impacts are incorporated through the allocation and trading of carbon allowance. A similar framework is proposed in \cite{Wan20236292}, which integrates local \ac{P2P} electricity trading with carbon emission allowance by accounting for demand-side emission obligations using a \ac{CEF} model. However, these frameworks do not provide explicit marginal or locational emission price signals to guide transactive decision-making. A carbon-aware \ac{DLMP} framework proposed in \cite{Lu2023835} co-optimizes electricity and carbon allowance at the distribution level under network constraints. However, carbon signals are introduced through emission balance constraints and corresponding dual variables within the \ac{OPF}, without providing a physically grounded or spatiotemporal interpretation of marginal emissions, particularly in the presence of \ac{ESS}. Distributed and privacy-preserving \ac{P2P} trading frameworks are developed in \cite{Wei20245595, Wu2024, Liu20253392}, where emission impacts are enforced via emission-cap constraints. While these approaches enhance operational adaptability, carbon is primarily treated as a constraint or trading obligation, and they do not yield economically grounded, locational emission prices suitable for transparent \ac{TEM} operation. Furthermore, all of these emission-aware \ac{TEM}s require iteration with the \ac{DSO} to update emission signals, thereby increasing computation time. 

In view of the aforementioned gaps, this paper proposes, for the first time, an emission-aware \ac{TEM} that explicitly integrates the upper grid \ac{MEI} signal, thus refining calculation of \ac{DER}s' spatiotemporal carbon footprint and providing further incentives for emission-aware operation of distribution systems. The \ac{TEM} serves as the vehicle for coordinating \ac{DER}s optimal trading also accounting for grid losses and congestion. Importantly, prosumers' transactions can have substantially different system-wide emission implications, as network losses and congestion introduce spatial dependence and energy storage introduces intertemporal dependence in the response of upstream grid procurement to local trading decisions. This paper extends our prior work \cite{yao2026}, which proposed a real-time grid \ac{MEI} based on the responsiveness of load-following generators to residual demand changes, enabling the emission-aware operation of standalone \ac{ESS}. 

This paper presents the following contributions:

\begin{itemize}

\item A carbon-accountable \ac{TEM} framework that extends the time-varying \ac{MEI} of the grid to bilateral energy transactions in distribution systems. The framework translates the system-wide emission signal into spatiotemporally differentiated emission costs embedded into prosumers' optimal actions, accounting for the impact of network losses and congestion on upstream energy requirements and the intertemporal coupling introduced by prosumers' \ac{ESS} operation.

%\item The framework explicitly quantifies and monetizes the marginal and total emission impacts of prosumer bilateral trades using tractable \ac{DLME}-based formulations, embedding verifiable emission responsibility directly into prosumers’ local optimization and enabling real-time carbon-aware trading without iterative OPF coordination or emission-signal recalculation.

% \item A data-driven \ac{DLME} regression model for locational emission sensitivity, linking historical dispatch outcomes to system and local residual demand, benchmarked through a set of ex-ante emission assessment formulations that quantify marginal, trade-level, and portfolio-level emission impacts with low computational overhead.

\item A data-driven \ac{DLME} regression model for locational emission sensitivity, linking historical dispatch outcomes to ex-ante local and system-wide features, benchmarked through a set of ex-ante emission assessment formulations that quantify marginal, trade-level, and portfolio-level emission impacts with low computational overhead. Thus, prosumers are enabled to make emission-aware trading decisions without iterative \ac{OPF} recalculations by the \ac{DSO}.

\end{itemize}

The rest of the paper is organized as follows. Section~\ref{sec:market-design} details the design of the transactive market, including the prosumers’ optimization formulations and the \ac{DSO}’s \ac{OPF} model. It also introduces the data-driven \ac{DLME} estimation framework and its tractable integration in the market. Section~\ref{sec:results} presents simulation results and analysis. Section~\ref{sec:conclusion} provides the conclusion and suggests future research directions.

\section{Methodology}\label{sec:market-design}

\begin{figure}[pos=t]
    \centering
    \includegraphics[width=0.48\textwidth]{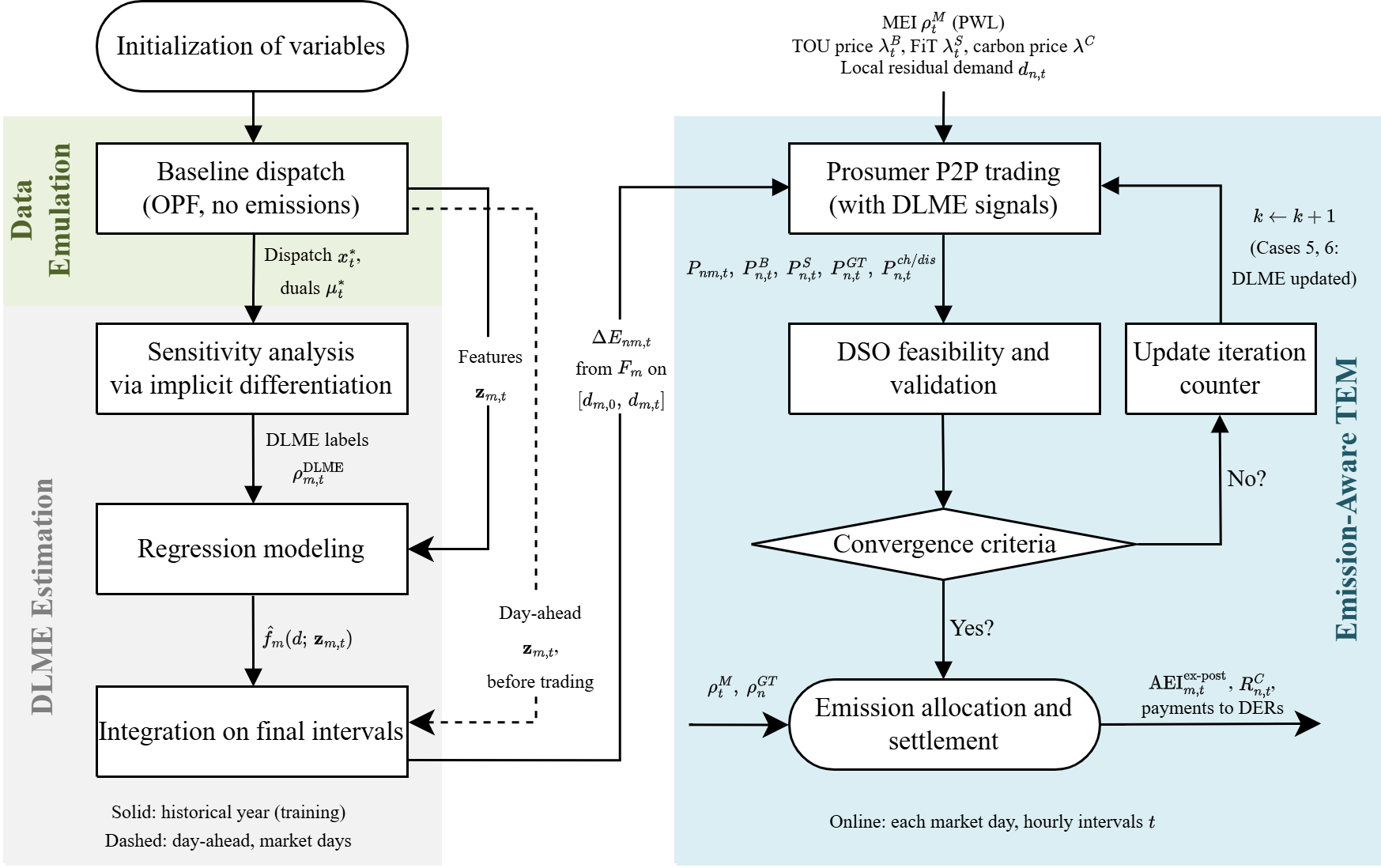}
    \caption{The proposed architecture for \ac{DLME}-driven emission-aware \ac{TEM}.}
    \label{fig: framework_overview}
\end{figure}

The overall design of the proposed emission-aware \ac{TEM} framework is depicted in Fig. \ref{fig: framework_overview}, illustrating the step-by-step process of data emulation, \ac{DLME} estimation, and emission-aware \ac{TEM}. First, based on economic baseline dispatch dataset, a data-driven \ac{DLME} estimation model produces location-specific marginal emission based on system-wide and local features. Second, an emission-aware \ac{TEM} incorporates \ac{DLME} signals directly into prosumers’ local optimization models, enabling them to quantify and monetize the emissions associated with prospective bilateral trades.

\subsection{Stage 1: Prosumers Transactive Energy Trading}\label{sec:prosumer-trading}

Each prosumer minimizes its total operating, trading, and emission-related costs subject to operational and market constraints. Thus, the power cost components of the objective function include local \ac{GT} generation costs, bilateral energy trade revenue or expenses, and grid energy exchange costs. The emission cost component monetizes the carbon impacts of local generation, bilateral trades, and grid exchanges using the carbon market rate. Thus, the prosumer’s objective function, denoted by $U_{n}^{\text{PR}}$, is formulated as follows.
\begin{equation}
U_{n}^{\text{PR}} =
\begin{aligned}
    \sum\limits_{t \in \mathcal{T}}  
    \big( a_n (P_{n,t}^{\text{GT}})^{2} + b_n P_{n,t}^{\text{GT}} + c_n + \lambda_{t}^{\text{C}} R_{n,t}^{\text{C}}
    + \\ \lambda_{t}^{\text{B}} P_{n,t}^{\text{B}} - \lambda_{t}^{\text{S}} P_{n,t}^{\text{S}} + \sum\limits_{m \in {\Omega_n}} \lambda_{nm,t} P_{nm,t}
    \big)\;\forall n \in \mathcal{N}
\end{aligned}
\label{U_PR}
\end{equation}

\noindent where $n,m \in \mathcal{N}$ denote prosumers, and $t \in \mathcal{T}$ denotes the hourly time intervals in the scheduling horizon. The set $\Omega_n$ represents the trading partners for prosumer $n$. $P_{n,t}^{\text{GT}}$ is the \ac{GT} output of prosumer $n$, with $a_n$ and $b_n$ being its quadratic and linear cost coefficients, and a bias term $ c_n$ capturing fixed, power-independent costs. $P_{nm,t}$ represents the bidirectional energy traded between prosumers $n$ and $m$. $\lambda _{nm,t}$ is the corresponding transactive price derived from the dual variables of the consensus constraints. The carbon market price is denoted by $\lambda_{t}^{\text{C}}$, and $R_{n,t}^{\text{C}}$ represents the emission credits procured by prosumer $n$. $P_{n,t}^{\text{B}}$ and $P_{n,t}^{\text{S}}$ denote the power imported from and exported to the upstream grid, priced at $\lambda_{t}^{\text{B}}$ and $\lambda_{t}^{\text{S}}$.

Constraints (\ref{PR_Upper}) limit the maximum power that a prosumer may exchange with the grid. The \ac{GT} output is restricted by the upper bounds in (\ref{GT_Limit_PR}). The \ac{ESS} charging and discharging powers are constrained by (\ref{ESS_Limit_PR}), while its state-of-charge (SoC) is governed by (\ref{SOC_PR}). Bilateral energy trades are bounded by the limits specified in (\ref{P_nm_Bound}).
\begin{equation}
0\le P_{n,t}^{\text{B}}\le\bar{P}_{n}^{\text{B}}, 0\le P_{n,t}^{\text{S}}\le\bar{P}_{n}^{\text{S}},\; \forall n \in \mathcal{N},t \in \mathcal{T}
\label{PR_Upper}
\end{equation}

\begin{equation}
P_{n,t}^{\text{GT}}\le\bar{P}_{n}^{\text{GT}}, \; \forall n \in \mathcal{N},t \in \mathcal{T}
\label{GT_Limit_PR}
\end{equation}

\begin{equation}
P_{n,t}^{\text{ch}}\le\bar{P}_{n}^{\text{ch}},P_{n,t}^{\text{dis}}\le\bar{P}_{n}^{\text{dis}}, \; \forall n \in \mathcal{N},t \in \mathcal{T}
\label{ESS_Limit_PR}
\end{equation}

\begin{equation}
\begin{split}
\text{SoC}_{n,t} = \text{SoC}_{n,t-1} + \frac{\eta^{\text{ch}}P_{n,t}^{\text{ch}}}{B^{\text{max}}} - \frac{P_{n,t}^{\text{dis}}}{\eta^{\text{dis}}B^{\text{max}}},\\
0 \le \text{SoC}_{n,t} \le 1, \; \forall n \in \mathcal{N}, t \in \mathcal{T}
\end{split}
\label{SOC_PR}
\end{equation}

\begin{equation}
-\bar{P}_{nm}\le P_{nm,t}\le\bar{P}_{nm}, \; \forall n \in \mathcal{N},t \in \mathcal{T}
\label{P_nm_Bound}
\end{equation}

\noindent where $\bar{P}_{n}^{\text{B}}$ and $\bar{P}_{n}^{\text{S}}$ denote the maximum power that prosumer $n$ can import from or export to the grid. $\bar{P}_{n,t}^{\text{GT}}$ specifies the rated output of the \ac{GT} unit. $P_{n,t}^{\text{ch}}$ and $P_{n,t}^{\text{dis}}$ represent the charging and discharging power of the \ac{ESS}, bounded by $\bar{P}_{n}^{\text{ch}}$ and $\bar{P}_{n}^{\text{dis}}$, respectively. The \ac{ESS} charging and discharging efficiencies are $\eta^{\text{ch}}$ and $\eta^{\text{dis}}$. $\text{SoC}_{n,t}$ is the SoC at the end of interval $t$, $\text{SoC}_{n,0}$ is the initial SoC, and $B^{\text{max}}$ is the \ac{ESS} energy capacity. $\bar{P}_{nm}$ defines the bilateral transfer limit on the energy traded between prosumer $n$ and $m$.

Constraint (\ref{PR_P_Balance}) ensures that power injections and withdrawals for prosumer $n$ at time step $t$ are balanced. Constraint (\ref{PR_R_Balance}) tracks the prosumers' emission credits.
\begin{equation}
\begin{split}
 P_{n,t}^{\text{B}} - P_{n,t}^{\text{S}} +P_{n,t}^{\text{GT}}+P_{n,t}^{\text{dis}}- P_{n,t}^{\text{ch}} + \sum_{m\in \Omega_n} P_{nm,t} = d_{n,t}
\\ \forall n \in \mathcal{N},t \in \mathcal{T}
\end{split}
\label{PR_P_Balance}
\end{equation}

\begin{equation}
\begin{split}
R_{n,t}^{\text{C}} = \rho _{t}^{\text{M}}P_{n,t}^{\text{B}} + \rho_n ^{\text{GT}}P_{n,t}^{\text{GT}}+ \sum\limits_{m\in \Omega_n}{\Delta E_{nm,t}}\\
\; \forall n \in \mathcal{N}, t \in \mathcal{T}
\end{split}
\label{PR_R_Balance}
\end{equation}

\noindent where prosumer’s local residual demand is denoted by $d_{n,t}$ after accounting for \ac{PV} generation. In the right-hand side of (\ref{PR_R_Balance}), the first term represents emissions associated with grid purchases, weighted by the \ac{MEI} $\rho_{t}^{\text{M}}$, proposed in our prior work \cite{yao2026}. The second term captures emissions from local generation, weighted by the generator's emission factor $\rho^{\text{GT}}_{n}$. The final term accounts for the emission impact of bilateral trades, computed using the \ac{DLME}-based emission assessment introduced in Sections~\ref{sec:dlme-estimation} and~\ref{sec:emission-assessment}.

The \ac{TEM} is cleared using a distributed \ac{ADMM} algorithm that iteratively coordinates bilateral trades while preserving the privacy of prosumers, described by Algorithm 1 and incorporating the following stopping criterion:
\begin{equation}
\begin{aligned}
&\sum\limits_{n\in \mathcal{N}}\sum\limits_{t\in \mathcal{T}}\sum\limits_{m\in \Omega_n}\big( {{(P_{nm,t}^{k+1}-P_{nm,t}^{k})}^{2}} \\
&\quad +{{(P_{nm,t}^{k+1}+P_{mn,t}^{k+1})}^{2}} \big)\le \varepsilon, \; \forall n\in \mathcal{N}, m\in \Omega_n, t \in \mathcal{T}
\end{aligned}
\label{Stopping_Criteria}
\end{equation}

\noindent where $k$ is the \ac{ADMM} iteration index and $\gamma>0$ is the penalty parameter enforcing consensus on traded energy quantities. In Step 9, each local problem (\ref{U_PR}) is augmented with the quadratic consensus penalty \cite{Erseghe20142370, Xia2023606, Lu2023835}.

\begin{figure}[pos=t]

\noindent\rule{\linewidth}{0.8pt}

\noindent\makebox[\linewidth][l]{\textbf{Algorithm 1} \ac{P2P} Trading Algorithm}
\vspace{-0.15cm}

\noindent\rule{\linewidth}{0.4pt}

\begin{algorithmic}[1]
\vspace{-0.15cm}
\STATE \textbf{Input:} $\rho _{n}^{\text{GT}},\bar{P}_{n}^{\text{B}},\bar{P}_{n}^{\text{S}},\bar{P}_{n}^{\text{GT}},\bar{P}_{n}^{\text{ch}},\bar{P}_{n}^{\text{dis}},\bar{P}_{nm},\, \forall n \in \mathcal{N}$
\STATE \textbf{Input:} $\lambda_{t}^{\text{B}},\lambda_{t}^{\text{S}},\rho _{t}^{\text{M}}, B^{\text{max}},\eta^{\text{ch}}, \eta^{\text{dis}}, \gamma, \, \forall t \in \mathcal{T}$

\STATE Initialize set of prosumers $\mathcal{N}$ and time intervals $\mathcal{T}$
\STATE Initialize $\lambda_{nm,t}$ = $(\lambda_{t}^{\text{B}} + \lambda_{t}^{\text{S}})/2, P_{nm,t}^0=0,\ \forall n \in \mathcal{N}, m \in \Omega_n, t \in \mathcal{T}$
\WHILE{stopping criterion (\ref{Stopping_Criteria}) not satisfied}
    \FOR{$n \in \mathcal{N}$}
        \FOR{$t \in \mathcal{T}$}
            \STATE \textbf{Input:} $\lambda^{k}_{nm,t}, P^{k}_{nm,t}, P^{k}_{mn,t},\ \forall m \in \Omega_n$
            \STATE Update bilateral trades $P^{k+1}_{nm,t},\ \forall m \in \Omega_n$ using (\ref{U_PR})--(\ref{PR_R_Balance})
        \ENDFOR
    \ENDFOR
    \FOR{$n \in \mathcal{N}$}
        \FOR{$t \in \mathcal{T}$}
            \STATE \textbf{Input:} $\lambda _{nm,t}^{k},P^{k+1}_{nm,t}, P^{k+1}_{mn,t},\ \forall m \in \Omega_n$        
            \STATE $\lambda_{nm,t}^{k+1} = \lambda _{nm,t}^{k} + \gamma (P_{nm,t}^{k+1} + P_{mn,t}^{k+1})/2,\ \forall m \in \Omega_n$
        \ENDFOR
    \ENDFOR
\ENDWHILE
\RETURN $P^{k+1}_{nm,t},\ \lambda^{k+1}_{nm,t},\ \forall n \in \mathcal{N}, m \in \Omega_n, t \in \mathcal{T}$
\vspace{-0.2cm}

\end{algorithmic}

\noindent\rule{\linewidth}{0.8pt}

\label{alg:p2p_admm}
\end{figure}

% \begin{enumerate}
% \item At each iteration $k$, each prosumer solves its local optimization problem (\ref{U_PR}) - (\ref{PR_R_Balance}) in parallel using the current bilateral prices $\{\lambda^{k}_{nm,t}\}$. The local problem enforces operational and trading constraints, and evaluates emissions through the selected \ac{DLME}-based assessment. The solution yields updated bilateral trades $\{P^{k+1}_{nm,t}\}$ for all $m\in\Omega_n$, $t\in\mathcal{T}$.
% \item Each prosumer then communicates only its updated trading decisions $P^{k+1}_{nm,t}$ to the corresponding peers, keeping internal costs, states, and device information private.
% \item After receiving peer updates, each prosumer updates its bilateral prices and computes the corresponding residuals according to the following \ac{ADMM} recursions:

% \begin{equation}
% \begin{aligned}
% \lambda _{nm,t}^{k+1}=\lambda _{nm,t}^{k}-\rho (P_{nm,t}^{k+1}-P_{mn,t}^{k+1})/2,\\
% \forall n\in \mathcal{N}, m\in \Omega_n, t \in \mathcal{T}
% \end{aligned}
% \end{equation}

% \noindent where $\rho$ is the penalty factors, $\rho>0$.

% \item The \ac{DSO} aggregates the broadcast residuals and evaluates the global stopping criteria. If the primal and dual residuals fall below a prescribed tolerance $\varepsilon$, the algorithm terminates; otherwise, the iterations continue from Step 1. Adaptive tuning of the penalty parameter $\rho$ is applied to balance primal and dual progress without altering the underlying update equations.

% \end{enumerate}

\subsection{Data-Driven \ac{DLME} Estimation}\label{sec:dlme-estimation}

\ac{DLME} estimation derives node-specific signals that quantify the marginal effect of net-load changes on system-wide emissions by using historical dispatch results\footnote{Without access to historical \ac{DLME} data, economic baseline schedules can be simulated using tractable \ac{OPF} models, which approximate rational economic dispatch subject to operational constraints. Although they do not capture the full complexity of real-world market operations, the resulting dispatch provides a practical basis for constructing a historical \ac{DLME} dataset.}. The overall emissions within the distribution system in the economic dispatch problem originate from the carbon-intensity outputs of \ac{GT} and energy procurements from the transmission grid. Without loss of generality, linear emission rates are assumed for all generators and grid procurements, i.e., $\bm{\rho} = [\rho^{\text{GT}}_{n}, \rho_{t}^{\text{M}}]_{\forall n \in \mathcal{N}, \forall t \in \mathcal{T}} \in \mathbb{R}^{N+T}$. Consequently, the total system emission over the entire time horizon can be calculated as follows:
\begin{equation}
\begin{aligned}
E=\sum\limits_{t\in \mathcal{T}}\rho_{t}^{\text{M}}P_{t}^{\text{B}}+\sum\limits_{t\in \mathcal{T}}\sum\limits_{n\in \mathcal{N}}\rho^{\text{GT}}_{n}P_{n,t}^{\text{GT}}
\end{aligned}
\end{equation}

The \ac{DLME} represents the incremental change of total system emissions $E$ in response to a unit load change at a specific location, i.e.:
\begin{equation}
\begin{aligned}
\bm{\rho} ^{\text{DLME}}=\nabla E(\bm{d})=\frac{\partial E}{\partial \bm{d}}
\label{DLME_Cen}
\end{aligned}
\end{equation}

\noindent where $\bm{\rho} ^{\text{DLME}}=[\rho_{i,t} ^{\text{DLME}}]_{\forall i \in \mathcal{I}, t \in \mathcal{T}} \in \mathbb{R}^{T\times I}$ is the vector of \ac{DLME} values, and $\bm{d} = [d_{i,t}]_{\forall i \in \mathcal{I}, t \in \mathcal{T}}$ is the vector of nodal demand $d_{i,t}$. $E(\bm{d})$ is the total emission as a function of nodal demands. Since total emissions $E$ depend on nodal demand $\bm{d}$ through system operating variables, the multivariable chain rule is applied to (\ref{DLME_Cen}), as follows:
\begin{equation}
\begin{aligned}
\bm{\rho} ^{\text{DLME}}=\nabla E(\bm{d})=\frac{\partial E}{\partial \bm{d}}=\frac{\partial E(\bm{x})}{\partial \bm{x}}\frac{\partial \bm{x}}{\partial \bm{d}}
\label{DLME_Chain}
\end{aligned}
\end{equation}

\noindent where $\bm{x} = [P_{n,t}^{\text{PV}}, P_{n,t}^{\text{GT}}, P_{t}^{\text{M}}]_{\forall n \in \mathcal{N}, t \in \mathcal{T}} \in \mathbb{R}^{T\times (2N+1)}$ denotes the dispatch decision variables, where $P_{n,t}^{\text{PV}}$ is the output of \ac{PV} system. The gradient $\partial E / \partial \bm{x}$ gives the marginal emission coefficients of each generation or procurement source under linear emission rates. Note that \ac{ESS} actions are not explicitly included since batteries do not directly emit; however, storage introduces temporal coupling and indirectly affects generator dispatch and grid procurement, thereby influencing time-dependent \ac{DLME}. This extends our previous work, which established a transmission-level \ac{MEI} model linking residual demand to marginal supply behaviour \cite{yao2026}.

As per (\ref{DLME_Chain}), the calculation of \ac{DLME} involves computing the sensitivity $\partial \bm{x}/\partial \bm{d}$, which indicates how the optimal generation dispatch and grid procurement respond to demand changes. Prior studies typically obtain these sensitivities by deriving explicit analytical expressions, which becomes cumbersome and error-prone for large-scale systems with network constraints and time-coupled variables such as \ac{ESS} dynamics. In contrast, the implicit function theorem provides a more straightforward way to obtain the required Jacobian from the KKT conditions $K(\bm{x}, \bm{d})$ in dynamic convex optimization problems, as described next \cite{dontchev2009implicit}.

\textit{Lemma 1}: Suppose the KKT system $K(\bm{x}, \bm{d})$ is continuously differentiable with respect to $\bm{x}$ and $\bm{d}$ in a neighborhood of $(\bm{x}_0, \bm{d}_0)\in \mathbb{R}^{T\times (2N+1)} \times \mathbb{R}^{T\times I}$, and satisfies $K(\bm{x}_0, \bm{d}_0) = 0$. This implies that $\bm{x}_0$ is an optimal solution for the demand $d_0$. The differentiability condition holds since the optimization problem is convex and smooth \cite{boyd2004convex}. Furthermore, suppose the Jacobian $\partial K/\partial \bm{x}$, denoted as $J_x K(\bm{x}_0, \bm{d}_0)$, is nonsingular at $(\bm{x}_0, \bm{d}_0)$. This ensures that the solution mapping $\bm{x}(\bm{d})$ is locally well-defined and differentiable in a neighbourhood of $\bm{d}_0$. This requires the linear independence constraint qualification, strict complementarity, and the second-order sufficient conditions \cite{nocedal1999numerical}. Strict complementarity is not guaranteed in practice. A weakly active constraint, i.e., one that is just binding with a near-zero multiplier, makes $J_x K$ ill-conditioned. To keep the system solvable at every timestep, primal and dual regularization terms are added to the diagonal of $J_x K$ \cite{Greif201449}.
% Here, the proof of the Jacobian non-singularity and the second-order sufficient condition for $\bm{d}_0$ is trivial given the problem convexity; for more details, refer to \cite{nocedal1999numerical}.
%Such nonsingularity typically holds under the Linear Independence Constraint Qualification, and the second-order sufficient condition, which together guarantee the local uniqueness of the KKT solution and invertibility of the Jacobian \cite{nocedal1999numerical}. 

By differentiating both sides of the relevant KKT conditions $K(\bm{x}, \bm{d})$ with respect to $\bm{d}$, we obtain:
\begin{equation}
\frac{\partial K}{\partial \bm{x}}\frac{\partial \bm{x}}{\partial \bm{d}}+\frac{\partial K}{\partial \bm{d}}=0
\end{equation}

\noindent where $\partial K/\partial \bm{x}$ is the Jacobian of the KKT equations $K$ with respect to the decision variables $\bm{x}$, also denoted as $J_x K(\bm{d}_{0},\bm{x}_0)$; $\partial K/\partial \bm{d}$ is the Jacobian of the KKT equations $K$ with respect to the load demand $\bm{d}$, also denoted as ${J_d}K(\bm{d}_{0},\bm{x}_0)$. Rearranging the above equation yields:
\begin{equation}
\frac{\partial \bm{x}}{\partial \bm{d}}=-{J_x}K{(\bm{d}_{0},\bm{x}_0)^{-1}}{J_d}K(\bm{d}_{0},{\bm{x}_0})
\label{eq:DLME_imp}
\end{equation}

The implicit derivative of the convex optimization solution can obtain the sensitivity matrix $\partial \bm{x}/\partial \bm{d}$. The \ac{DLME} is then derived by propagating $\partial \bm{x}/\partial \bm{d}$ and scaling the results by the emission rates $\partial E / \partial \bm{x}$ as per (\ref{DLME_Chain}). The forward error bound of each solve is estimated by the LAPACK driver \textit{dgesvx} \cite{anderson1999lapack}. A node-timestep pair is excluded from the \ac{DLME} dataset if its \ac{OPF} is not optimal or this bound exceeds a threshold.

The sensitivity model presented in (\ref{eq:DLME_imp}) can be used to emulate historical data for a regression model across local and system operating conditions, enabling real-time signal assessment without re-solving the computationally-expensive dispatch. Hence, at node $i$ and time $t$, \ac{DLME} is represented as a function of the features selected from the ex-ante candidates, as reported in Table~\ref{tab:DLME_features}; a Spearman-Pearson feature selection method is employed to identify most relevant features. The grid \ac{MEI} and nodal voltage are removed as redundant, as they are highly correlated with the system residual demand and branch flow, respectively. The system-wide feature $s_t$ is created by subtracting inflexible injections from total demand to approximate the share supplied by marginal resources; the local feature $d_{i,t}$ is the net withdrawal at node $i$ after accounting for non-dispatchable injections. Since the local \ac{GT} dispatch, branch flow, substation import, and maximum line loading of interval $t$ depend on the market outcome, their values at interval $t$ are taken from the baseline day-ahead \ac{OPF}. The features other than $d_{i,t}$ are collected in $\bm{z}_t$. Thus, the \ac{DLME} regression model can be presented as follows:
\begin{equation}
\bm{\rho}^{\text{DLME}} = f(\bm{d},\bm{z})
\label{DLME_Reg}
\end{equation}

% \noindent where $f(\cdot)$ denotes the regression mapping. Before estimation, the dataset is preprocessed to enhance robustness and numerical conditioning: clear outliers caused by solver tolerances are removed, extreme quantiles are clipped to reduce leverage, and each predictor is standardized to have a mean of zero and a variance of one. A separate model is fitted at each node using low-order polynomial regression with interactions. For a quadratic specification, the fitted surface takes the form:

% \begin{equation}
% \rho^{\mathrm{DLME}}_{i,t}
% = \beta_{i,0} + \beta_{i,1} \tilde s_{t} + \beta_{i,2} \tilde d_{i,t}
% + \beta_{i,3} \tilde s_{t}^{2} + \beta_{i,4} \tilde d_{i,t}^{2}
% + \beta_{i,5} \tilde s_{t}\tilde d_{i,t}
% \label{DLME_Regression_Formulation}
% \end{equation}

% \noindent where $(\tilde d_{i,t},\tilde s_t)$ represent the standardised versions of $(d_{i,t},s_t)$ calculated using training-set means and standard deviations. Standardization enhances numerical conditioning and aligns coefficients on comparable scales, without introducing additional decision variables. The fitted mapping, therefore, produces a node-specific, time-varying signal that responds smoothly to both local and system conditions and can be evaluated with minimal computational effort.

\noindent where $f(\cdot)$ denotes the regression mapping. A separate model is fitted at each node using \ac{LightGBM} regression. The fitted mapping, therefore, produces a node-specific, time-varying signal that responds smoothly to both local and system conditions and can be evaluated with minimal computational effort.

\begin{table}[!t]
\centering
\caption{Candidate and selected features of the \ac{DLME} estimator.}
\label{tab:DLME_features}
\renewcommand{\arraystretch}{1.1}
\begin{tabular}{llcc}
\toprule
\textbf{Feature} & \textbf{Symbol} & \textbf{Time index} & \textbf{Selected} \\
\midrule
Local residual demand      & $d_{i,t}$                     & $t$   & Yes \\
System residual demand     & $s_t$                         & $t$   & Yes \\
Grid \ac{MEI}              & $\rho^{\text{M}}_t$           & $t$   & No  \\
Wholesale price            & $\lambda^{\text{B}}_t$        & $t$   & Yes \\
Hour of day (sine, cosine) & $h_t$                         & $t$   & Yes \\
Local \ac{GT} dispatch     & $P^{\text{GT}}_{i,t}$         & $t$   & Yes \\
Branch flow                & $P_{ki,t}$                    & $t$   & Yes \\
Nodal voltage              & $V_{i,t}$                     & $t$   & No  \\
Substation import          & $P^{\text{B}}_t$              & $t$   & Yes \\
Maximum line loading       & $\ell^{\max}_t$               & $t$   & Yes \\
\bottomrule
\end{tabular}
\end{table}

\subsection{\ac{DLME}-Based Locational Emission Assessment}\label{sec:emission-assessment}

In the proposed \ac{TEM}, the data-driven \ac{DLME} formulation enables buyer $n$ to estimate the emission impacts associated with purchasing energy $P_{nm,t}\ge 0$ from seller $m$ using the model expressed by (\ref{DLME_Reg}). Building on this model, this subsection introduces three emission assessment methods to calculate the estimated emissions of bilateral trades $\Delta E_{nm,t}$, i.e., the pointwise \ac{DLME}, the trade-integrated \ac{DLME}, and the system-integrated \ac{DLME}.

% This enables each participant to make local, emission-aware decisions without iterative coordination with the \ac{DSO}. 

The pointwise \ac{DLME} evaluates the \ac{MEI} at the seller’s operating point and applies it to the traded quantity. It therefore reflects the instantaneous change in system-wide emissions caused by a marginal perturbation at node $m$. Under this method, prosumer $n$ incorporates an emission cost term into its objective for the trade with prosumer $m$, computed using the pointwise \ac{DLME} signal:
\begin{equation}
\Delta E_{nm,t} = f(d^{*}_{m,t},\bm{z})P_{nm,t}
\label{Pointwise_DLME_Obj}
\end{equation}

\noindent where $\Delta E_{nm,t}$ denotes the total change in system-wide carbon emissions resulting from an energy trade between buyer $n$ and seller $m$. The function $f(d^{*}_{m,t},\bm{z})$ represents the pointwise \ac{DLME} of seller $m$ estimated by buyer $n$, evaluated at the post-trade generation level $d^{*}_{m,t} = d_{m,t} + P_{nm,t}$ and the prevailing market features $\bm{z}$. Multiplying this marginal emission intensity by the traded quantity $P_{nm,t}$ yields the corresponding incremental emissions. While the pointwise \ac{DLME} captures the marginal emission change with respect to nodal demand, it represents only infinitesimal sensitivities. Actual bilateral trades typically result in non-marginal adjustments to a seller's operating point. When the deviation is significant, applying a marginal value alone misrepresents the true emission impact because it ignores the cumulative effect of emissions along the entire adjustment path.

To address this limitation, the trade-integrated \ac{DLME} evaluates the total emission change associated with a finite adjustment in the seller's demand. This is achieved by integrating the \ac{DLME} function over the interval from the original demand to the post-trade demand. Since local demand $\bm{d}$ is a decision variable in the market optimization and the market features $\bm{z}$ can be treated as fixed over short horizons, each prosumer incorporates an emission cost term obtained by integrating $f(\bm{d},\bm{z})$ with respect to $\bm{d}$. 
\begin{equation}
\begin{aligned}
\Delta E_{nm,t} = \int_{d_{m,t}}^{d^{*}_{m,t}} f(\xi,\bm{z}) d\xi
\label{DLME_Trade_Int}
\end{aligned}   
\end{equation}

(\ref{DLME_Trade_Int}) evaluates the emission impact over the entire adjustment range from the seller's pre-trade local residual demand $d_{m,t}$ to the post-trade value $d_{m,t}^{*}$. The integration accounts for the total emissions resulting from a finite trade adjustment $P_{nm,t}$. However, for post-operation settlement, emission responsibility is determined by the \ac{AEI} of the seller’s full generation portfolio. To align ex-ante guidance with this ex-post accounting rule, the system-integrated \ac{DLME} generalizes the trade-integrated approach by integrating the \ac{DLME} function from the seller's minimum local residual demand $d_{m,0}$ in the historical data, fixed for all $t$, up to the seller’s post-trade generation level and normalizing by the corresponding range. The resulting value is then used in the buyer’s objective to price emissions consistently with the seller’s post-trade \ac{AEI}.
\begin{equation}
\begin{aligned}
\Delta E_{nm,t} = \frac{\int_{d_{m,0}}^{d^{*}_{m,t}} f(\xi,\bm{z}) d\xi}{d^{*}_{m,t}-d_{m,0}}P_{nm,t}
\label{DLME_System_Int}
\end{aligned}
\end{equation}

\noindent where the integral computes the emissions associated with producing electricity from $d_{m,0}$ up to the seller’s post-trade output level. Dividing this quantity by $d^{*}_{m,t}-d_{m,0}$ yields the estimated \ac{AEI} of the seller’s full generation portfolio. The transaction is assigned an emission cost proportional to this portfolio-wide \ac{AEI}.

The trade-integrated and system-integrated emission assessment methods can account for the embedded cumulative emission; however, calculating the integral of a nonlinear or nonconvex \ac{DLME} function is computationally intensive, posing challenges for real-time implementations. Thus, this subsection derives a tractable formulation for the trade-integrated \ac{DLME}, which can be extended to the system-integrated case. 

For computational efficiency, the function $f_i(\bm{d},\bm{z})$ is approximated by several piecewise affine functions with respect to $\bm{d}$, with segment coefficients dependent on $\bm{z}$. The local demand range is partitioned into $K$ contiguous intervals with breakpoints $\{\bm{d}_k\}_{k \in \mathcal{K}}$, where the ordering condition satisfies $\mathcal{K} = \{0, 1, \dots, K\}$ and the $k$-th segment spans $[\bm{d}_{k-1}, \bm{d}_k]$. Within each segment, the \ac{DLME} is approximated by an affine function of the post-operation demand $\xi$:
% \begin{equation}
% f(\xi, s) =
% \begin{cases}
% a_{1} \, \xi + b_{1}\bm{s} + c_{1}\xi\bm{s} + g_{1} \bm{s}^2 + h_{1},  \xi \in [\bm{d}_{0}, \bm{d}_{1}], \\
% a_{2} \, \xi + b_{2}\bm{s} + c_{2}\xi\bm{s} + g_{2} \bm{s}^2 + h_{2},  \xi \in [\bm{d}_{1}, \bm{d}_{2}], \\
% \quad \vdots \\
% a_{K} \, \xi + b_{K}\bm{s} + c_{K}\xi\bm{s} + g_{K} \bm{s}^2 + h_{K},  \xi \in [\bm{d}_{K-1}, \bm{d}_{K}]
% \end{cases}
% \label{eq:DLME_piecewise}
% \end{equation}
\begin{equation}
f(\xi, \bm{z}) =
\begin{cases}
a_{1}(\bm{z}) \, \xi + h_{1}(\bm{z}), \; \xi \in [\bm{d}_{0}, \bm{d}_{1}], \\
a_{2}(\bm{z}) \, \xi + h_{2}(\bm{z}), \; \xi \in [\bm{d}_{1}, \bm{d}_{2}], \\
\quad \vdots \\
a_{K}(\bm{z}) \, \xi + h_{K}(\bm{z}), \; \xi \in [\bm{d}_{K-1}, \bm{d}_{K}]
\end{cases}
\label{eq:DLME_piecewise}
\end{equation}

% \noindent where $a_k$, $b_k$, $c_k$, $g_k$, and $h_k$ are the segment-specific coefficients obtained from the regression-based approximation.
\noindent where $\bm{z}$ collects the market features other than $\bm{d}$, and $a_k(\bm{z})$ and $h_k(\bm{z})$ are the segment-specific coefficients obtained from the \ac{LightGBM} estimates at the two breakpoints of each segment. Integrating $f(\xi, \bm{z})$ over each segment produces a quadratic expression in $\bm{d}$, resulting in a piecewise quadratic representation of the emission change $\Delta E$. Let $F(\bm{d},\bm{z})$ denote the antiderivative of $f(\bm{d},\bm{z})$ with respect to $\bm{d}$:
\begin{equation}
F(\bm{d},\bm{z})\ \triangleq\ \int_{d_{m,0}}^{d} f(\xi,\bm{z})\,\mathrm{d}\xi,
\label{eq:F_def_sos2}
\end{equation}

The \ac{DLME} integration in (\ref{DLME_Trade_Int}) is then exactly equal to an algebraic $F$-difference:
\begin{equation}
\begin{aligned}
\Delta E(\Delta \bm{d}^{*})
= F(\bm{d}^{*},\bm{z})-F(\bm{d},\bm{z})
\label{DLME_Int_F}
\end{aligned}
\end{equation}

The updated demand $\bm{d}^*$ is represented as a convex combination of breakpoints using auxiliary variables $\{\alpha_k\}_{k \in \mathcal{K}}$:
\begin{equation}
\bm{d}^* = \sum_{k \in \mathcal{K}} \alpha_k \bm{d}_k,
\quad \sum_{k \in \mathcal{K}} \alpha_k = 1, \quad \alpha_k \ge 0, \ \forall k \in \mathcal{K}.
\label{eq:convex_combination}
\end{equation}

The \ac{SOS2} is imposed on $\{\alpha_k\}$ to ensure that at most two adjacent breakpoints are active in any feasible solution. This enforces that $\bm{d}^*$ lies within a single interval $[\bm{d}_{k-1}, \bm{d}_k]$ and that the integral of $f(\xi,\bm{z})$ with respect to $\xi$ is approximated by interpolating its precomputed values at the two breakpoints of the active segment. This interpolation is exact at the breakpoints, and its error within a segment decreases as $K$ increases. Moreover, it affects only the ex-ante emission cost in the prosumers' objectives, while the reported emissions are obtained from the ex-post \ac{CEF}-based settlement. Its effect is included in the emission estimation error against the \ac{CEF} reported in Section~\ref{sec:performance}.
% can be expressed in closed form for the corresponding active segment, i.e.,
\begin{equation}
\begin{aligned}
F(\bm{d}^{*},\bm{z}) \simeq \sum_{k=0}^K \alpha_{k}\, F_{k}(\bm{d}_{k}, \bm{z})
\label{F_SOS2}
\end{aligned}
\end{equation}

Thus, the trade-related emission integral in \eqref{DLME_Int_F} becomes:
\begin{equation}
\begin{aligned}
\Delta E_{nm} &= F_m(\bm{d}_{m}^*,\bm{z})-F_m(\bm{d}_{m},\bm{z}) \\
&\simeq \sum_{k=0}^{K} \alpha_{m,k}\, F_{m,k}(\bm{d}_{m,k}, \bm{z}) - F_m(\bm{d}_{m},\bm{z})
\label{DLME_Int_F_Trade}
\end{aligned}
\end{equation}

\noindent where $F_m(\bm{d}_{m},\bm{z})$ denotes the antiderivative evaluated at the seller $m$’s original demand, which can be pre-computed before optimization and thus requires no linear approximation. The \ac{SOS2} constraints enable the model to identify the active segment without requiring binary variables, thereby preserving convexity and ensuring scalable computation. The approximation accuracy is tunable by adjusting the number of breakpoints $K$, enabling a flexible balance between computational efficiency and modeling fidelity.

\subsection{Stage 2: \ac{DSO} \ac{OPF} for Feasibility and Validation}\label{sec:dso-opf}

Leveraging its system-wide visibility as a neutral and non-profit entity, the \ac{DSO} serves as the supervisory and coordinating layer of the transactive market. In Stage 2, the \ac{DSO} solves an \ac{OPF} of the electrical distribution system with delivery-based trade mapping to verify network feasibility; if needed, the \ac{DSO} applies minimal trade adjustments to restore feasibility. Afterwards, it validates prosumer emission responsibilities based on realized flows and trades for settlement. The procedure begins with a feasibility validation, in which the cleared trades strategies are evaluated through an AC-\ac{OPF} to minimize total system operational cost as shown in (\ref{OPF_Dis}), subject to the network-level constraints (\ref{P_Limit_0}-\ref{VI_Limit}).
\begin{equation}
U^{\text{DSO}} = 
\begin{aligned}
  \sum\limits_{t \in \mathcal{T}}
    \big( \lambda_{t}^{\text{B}} P_{t}^{\text{B}} - \lambda_{t}^{\text{S}} P_{t}^{\text{S}}\big)
\end{aligned}
\label{OPF_Dis}
\end{equation}

Subject to:
\begin{equation}
\begin{split}
{{\lambda }_{0}}:\sum\limits_{k\in {{\pi }_{i}}}{ {{P}_{ki,t}}-{{I}_{ki,t}}{{r}_{ki}} }=-P_{t}^{\text{B}}+P_{t}^{\text{S}}+{{G}_{0}}{{V}_{0}},\\
\; \forall i \in \mathcal{I},t \in \mathcal{T}
\end{split}
\label{P_Limit_0}
\end{equation}

\begin{equation}
\begin{split}
{{\mu }_{0}}:\sum\limits_{k\in {{\pi }_{i}}}{ {{Q}_{ki,t}}-{{I}_{ki,t}}{{x}_{ki}}}=-Q_{t}^{\text{B}}+Q_{t}^{\text{S}}-{{B}_{0}}{{V}_{0}},\\
\; \forall i \in \mathcal{I},t \in \mathcal{T}
\end{split}
\label{Q_Limit_0}
\end{equation}

\begin{equation}
\begin{split}
\lambda _{i}:\sum\limits_{k\in {\pi }_{i}} {P}_{ki,t}-{I}_{ki,t}{r}_{ki} = 
\sum\limits_{j\in {\varphi }_i}{P}_{ij,t}-P_{i,t}^{\text{PR}}+P_{i,t}^{\text{D}} \\ +{G}_{i}{V}_{i}, \; \forall i \in \mathcal{I}, t \in \mathcal{T}
\end{split}
\label{P_Limit}
\end{equation}

\begin{equation}
\begin{split}
\mu _{i}:\sum\limits_{k\in {\pi }_{i}}{ {{Q}_{ki,t}}-{{I}_{ki,t}}{{x}_{ki}}}= 
\sum\limits_{j\in \varphi_i} Q_{ij,t}-Q_{i,t}^{\text{PR}}+Q_{i,t}^{\text{D}} \\ -B_{i}V_{i}, \; \forall i \in \mathcal{I}, t \in \mathcal{T}
\end{split}
\label{Q_Limit}
\end{equation}

\begin{equation}
\begin{split}
{{V}_{i,t}}-{{V}_{j,t}}= 2\left( {{r}_{ij}}{{P}_{ij,t}}+{{x}_{ij}}{{Q}_{ij,t}} \right)-{{I}_{ij,t}}[{{r_{ij}}^{2}}+{{x}_{ij}}{{}^{2}}], \\
\; \forall i \in \mathcal{I},ij \in \mathcal{L},t \in \mathcal{T}
\end{split}
\label{V_Drop}
\end{equation}

\begin{equation}
\frac{ {{P}_{ij,t}}^{2}+{Q}_{ij,t}^{2} }{{I}_{ij,t}} \le {V}_{i,t}, \; \forall i \in \mathcal{I},ij \in \mathcal{L},t \in \mathcal{T}
\label{SOCP}
\end{equation}

\begin{equation}
\eta _{l}^{+}:{{P}_{ij,t}}^{2}+{{Q}_{ij,t}^{2}}\le  {{\bar{S}}_{ij}}^{2} , \; \forall ij \in \mathcal{L}, t \in \mathcal{T}
\label{Line_Limit}
\end{equation}

\begin{equation}
\begin{split}
\eta _{l}^{-}:{({P}_{ij,t}-{{I}_{ij,t}}{r}_{ij})}^{2}+{({Q}_{ij,t}-{{I}_{ij,t}}{x}_{ij})}^{2}\le {{({{\bar{S}}_{ij}})}^{2}}, \\
\; \forall ij \in \mathcal{L}, t \in \mathcal{T}
\end{split}
\label{Line_Limit_2}
\end{equation}

\begin{equation}
{{({P_{t}^{\text{B}}-{P_{t}^{\text{S}}}})}^{2}}+{{({Q_{t}^{\text{B}}-{Q_{t}^{\text{S}}}})}^{2}}\le {(\bar{S}}^{\text{M}})^{2}, \; \forall t \in \mathcal{T}
\label{P_M_Limit}
\end{equation}

\begin{equation}
\begin{split}
\underset{\scriptscriptstyle-}{V}\le {{V}_{i,t}}\le \bar{V},0\le {{I}_{ij,t}}\le {{\bar{I}}_{ij}},\\
\; \forall i \in \mathcal{I},ij \in \mathcal{L}, t \in \mathcal{T}
\end{split}
\label{VI_Limit}
\end{equation}

In the above equations, $i \in \mathcal{I}$ denotes a node in the distribution network, and $ij \in \mathcal{L}$ represents a line connecting nodes $i$ and $j$. $P_{ij,t}$ and $Q_{ij,t}$ denote active and reactive power flows on line $ij$, $I_{ij,t}$ is the squared current magnitude, and $V_{i,t}$ is the squared voltage magnitude at node $i$. Line parameters $r_{ij}$ and $x_{ij}$ are the resistance and reactance, while $\bar{S}_{ij}$ and $\bar{I}_{ij}$ denote line apparent power and current limits. The \ac{DSO} objective $U^{\text{DSO}}$ minimizes the net cost of power exchange with the transmission grid, where $P_{i,t}^{\text{PR}}$ and $Q_{i,t}^{\text{PR}}$ represent the active and reactive power injections from prosumers at node $i$ obtained from Stage 1. $P_{i,t}^{\text{D}}$ and $Q_{i,t}^{\text{D}}$ are passive loads. $G_i$ and $B_i$ are nodal shunt conductance and susceptance. $\underline{V}$ and $\bar{V}$ are voltage bounds. Operational constraints include nodal power balance (\ref{P_Limit_0})-(\ref{Q_Limit}), network constraints (\ref{V_Drop})-(\ref{SOCP}), line flow limits (\ref{Line_Limit})-(\ref{Line_Limit_2}), substation power limit (\ref{P_M_Limit}), and voltage and current limits (\ref{VI_Limit}). The dual variables $\lambda_i$, $\mu_i$, and $\eta_l^{\pm}$ are associated with nodal power balance and network constraints.

If any violations of network feasibility are detected, the \ac{DSO} applies minimal adjustments to trades to restore feasibility. Once operational feasibility is validated, the \ac{DSO} conducts a post-operation emission assessment using the \ac{CEF} model to compute the \ac{AEI} and allocate each prosumer's actual emission responsibilities based on realized net demand or generation. The detailed formulation is taken from \cite{Yao202424364}. The \ac{AEI} and \ac{DLME} signals play complementary roles within the framework. The \ac{AEI} enables accurate ex-post emission accounting by reflecting actual power flows and dispatch decisions; however, its reliance on full AC-OPF simulations makes it computationally intensive for real-time use. Conversely, the data-driven \ac{DLME} provides a fast and adaptive estimate of marginal emission impacts suitable for real-time scheduling. Note that the proposed framework is not existentially reliant on the data-driven \ac{DLME} method; however, this method provides computational benefits by avoiding iterative updates of the actual \ac{DLME}, which depends on the cleared trades, with the \ac{DSO}, as discussed later in Section~\ref{sec:results}. Accordingly, the framework employs \ac{DLME} for ex-ante decision-making and \ac{CEF} for post-operation settlement, balancing computational efficiency with reliable emission accounting.

% Notably, the \ac{AEI} and \ac{DLME} signals play complementary roles in emission assessment within the framework. The \ac{AEI} enables accurate ex-post emission accounting by tracing actual power flows and generation dispatch after market clearing, making it suitable for the post-operation allocation of emission responsibilities. However, the accuracy requires full \ac{AC-OPF} results and involves substantial computational complexity, making it impractical to guide ex-ante decision-making or iterative market settlements.

% In contrast, the \ac{DLME} signal is derived from sensitivity-based analysis combined with data-driven regression, which maps historical values to key explanatory variables. This provides a computationally efficient and dynamic estimate of emission impacts, enabling market participants to integrate emission considerations into their bidding and scheduling decisions in real-time. However, the regression approach simplifies the nonlinear operational dynamics of the system and assumes conditions remain close to the historical dispatch. Thus, while \ac{DLME} effectively captures key emission patterns under typical conditions, it may diverge from actual emissions during periods of significant system change. Therefore, the proposed framework leverages \ac{DLME} for ex-ante operational guidance and \ac{CEF} for post-operation assessment, balancing efficiency, computational tractability, and accuracy across operational decision-making and ex-post validation phases.

\section{Results}\label{sec:results}

\subsection{Data and Test Systems}\label{sec:test-system}

\begin{figure}[pos=t]
    \centering
\includegraphics[width=\linewidth]{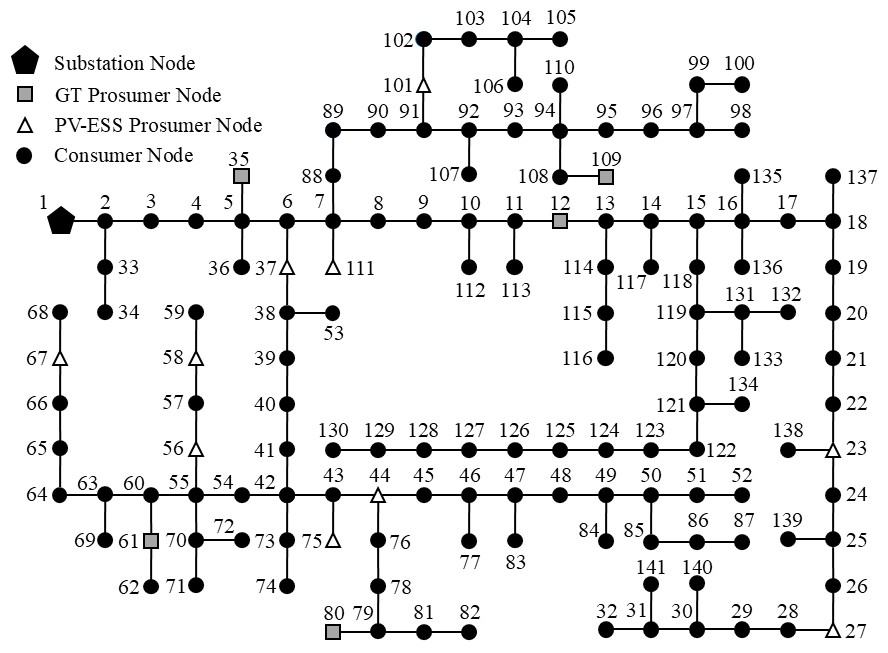} % adjust the width as necessary
    \caption{One-line diagram of the 141-node test system.}
    \label{141_node_system}
\end{figure}

This study uses the 141-node radial distribution test system from \cite{zhang2024two}, which has been widely adopted in distribution system optimization studies \cite{khodr2008maximum}. The system operates at 12.47 kV and consists of 141 nodes and 140 lines (Fig.~\ref{141_node_system}), with a total nominal loading of 14.05 MVA. Each node has its own hourly load time series, obtained by multiplying its nominal load by the heterogeneous load profiles obtained from \mbox{\cite{TeamNando_MVLV}}, normalized to their annual peaks. Days with congested hours are emulated by scaling all nodal loads further by a factor of 1.5; note that such a scaling mechanism increases the peak-to-valley difference and hence implicitly emulates systems experiencing a so-called ``duck curve'' \cite{haider2022flattening, denholm2015overgeneration}. Five prosumers are modelled as aggregated \ac{GT} portfolios connected to a single bus, each comprising four \ac{GT} units and one \ac{PV} unit, with the \ac{GT} capacities listed in Table~\ref{DERs_Parameter}. In addition, 10 other prosumers are equipped with a \ac{PV} unit and an \ac{ESS}.
% All remaining nodes are modelled as passive loads, with heterogeneous load profiles adopted from \cite{10716706}.
Feeder thermal limits and voltage constraints follow IEEE specifications \cite{khodr2008maximum}. \ac{DER} parameters are taken from \cite{10556757, Lu2023835}, while transmission-level residual demand and electricity prices are obtained from the Ontario IESO \cite{IESOReports}. \ac{PV} profiles are adopted from \cite{alotaibi2018incentive}, and the carbon price is fixed and set to $\$80/\text{tCO}_2$ based on Canada’s federal carbon pricing system \cite{ECCC}. Simulations are implemented in Pyomo and solved using IPOPT on a Windows laptop (Intel i7-1255U, 32 GB RAM).

\begin{table}[!t]
\renewcommand{\arraystretch}{1.3}
\caption{Installed capacity of \ac{GT} units (MW).}
\centering
\begin{tabular}{|c|>{\centering\arraybackslash}p{0.8cm}|>{\centering\arraybackslash}p{0.8cm}|>{\centering\arraybackslash}p{0.8cm}|>{\centering\arraybackslash}p{0.8cm}|}
\hline
GT-node & GT 1 & GT 2 & GT 3 & GT 4\\
\hline
1 & 0.5 & 0.3 & 0.3 & 1.0\\
2 & 0.6 & 0.4 & 0.6 & 1.5\\
3 & 0.5 & 0.3 & 0.6 & 1.0\\
4 & 0.5 & 0.5 & 0.5 & 1.0\\
5 & 0.6 & 0.6 & 1.5 & 1.0\\
\hline
\end{tabular}
\label{DERs_Parameter}
\end{table}

\subsection{Data-Driven \ac{DLME} Estimation Results}\label{sec:dlme-results}

This \hl{subsection} evaluates the accuracy of the \ac{DLME} estimation method using \hl{\mbox{\ac{LightGBM}} with the features in Table~\mbox{\ref{tab:DLME_features}}. The last 40 days of the year are held out for the market.} To avoid information leakage across time-coupled operating conditions, the \ac{DLME} samples \hl{of the remaining days} are split chronologically, where the first \hl{80\%} of time-indexed dispatch outcomes are used for training, and the remaining \hl{20\%} are reserved for out-of-sample testing. \hl{Timesteps are labeled congested if any line reaches its rating, and normal otherwise. Three samplings are compared: training and testing on normal timesteps only (N $\rightarrow$ N), on congested timesteps only (C $\rightarrow$ C), and on both (N \& C $\rightarrow$ N \& C), where congested training samples are oversampled to address class imbalance.} All \hl{test} results reported in this subsection refer to the \hl{20\%} prediction set\hl{, with normal and congested timesteps evaluated separately}.

\begin{table*}[!t]
\centering
\caption{\hl{Regression performance of the \mbox{\ac{LightGBM}} \mbox{\ac{DLME}} estimator across samplings and operating conditions.}}
\label{DLME_Est_Results}
\renewcommand{\arraystretch}{1.1}
\setlength{\tabcolsep}{4pt}
\footnotesize
\begin{tabular}{lcccccccccccc}
\toprule
\multirow{2}{*}{\textbf{Sampling}} &
\multicolumn{4}{c}{\textbf{Train}} &
\multicolumn{4}{c}{\textbf{Test (Normal)}} &
\multicolumn{4}{c}{\textbf{Test (Congested)}} \\
\cmidrule(lr){2-5} \cmidrule(lr){6-9} \cmidrule(lr){10-13}
&
\textbf{RMSE} & \textbf{MAE} & \textbf{sMAPE} & \textbf{$R^2$} &
\textbf{RMSE} & \textbf{MAE} & \textbf{sMAPE} & \textbf{$R^2$} &
\textbf{RMSE} & \textbf{MAE} & \textbf{sMAPE} & \textbf{$R^2$} \\
\midrule
N $\rightarrow$ N & 0.0101 & 0.0027 & 0.9817 & 0.9950 & 0.0218 & 0.0043 & 2.0425 & 0.9762 & -- & -- & -- & -- \\
C $\rightarrow$ C & 0.0115 & 0.0045 & 1.2759 & 0.9924 & -- & -- & -- & -- & 0.0275 & 0.0105 & 3.1316 & 0.9455 \\
N \& C $\rightarrow$ N \& C$^{*}$ & 0.0105 & 0.0029 & 1.0567 & 0.9946 & 0.0195 & 0.0046 & 1.9150 & 0.9810 & 0.0324 & 0.0122 & 3.4598 & 0.9243 \\
\bottomrule
\multicolumn{13}{l}{\scriptsize $^{*}$With class imbalance for congested samples.} \\
\end{tabular}
\end{table*}

\hl{As shown in Table~\mbox{\ref{DLME_Est_Results}}, the \mbox{\ac{LightGBM}} model trained on both sets achieves an \mbox{$R^2$} of 0.9810 in normal and 0.9243 in congested timesteps. Separate models give similar accuracy in normal timesteps, with an \mbox{$R^2$} of 0.9762, and higher accuracy in congested timesteps, with an \mbox{$R^2$} of 0.9455. Accuracy is lower in congested timesteps, which have fewer training samples.}

% \begin{equation}
% \begin{aligned}
% \rho^{\mathrm{DLME}}_{i,t}
% = 0.09064 + 0.05718 s_{t} + 0.01378 d_{i,t}
% - \\
% 0.00975 s_{t}^{2} - 0.00021 d_{i,t}^{2} +
% 0.00075 s_{t} d_{i,t}
% \end{aligned}
% \label{DLME_Regression_Results}
% \end{equation}

\begin{figure}[pos=t]
    \centering
    \includegraphics[width=\linewidth]{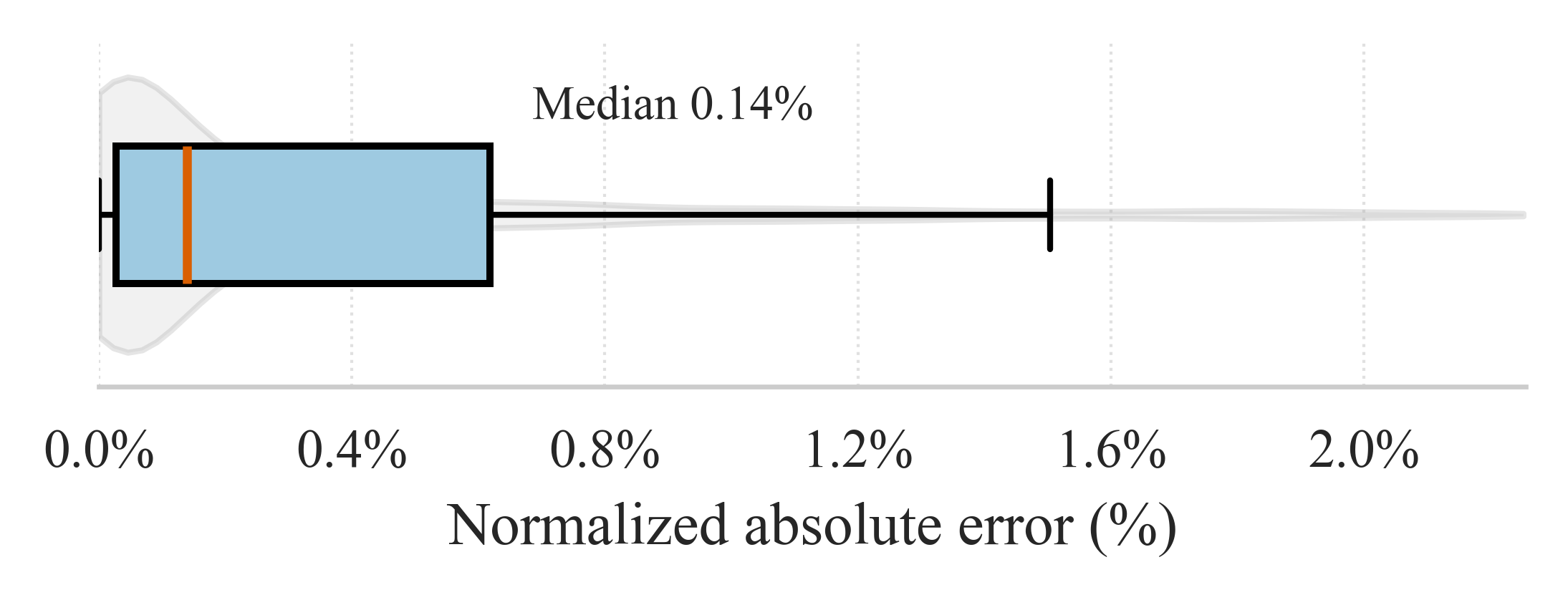}
    \caption{\hl{Normalized absolute error of the \mbox{\ac{LightGBM}} \mbox{\ac{DLME}} estimates.}}
    \label{DLME_RE_MAE}
\end{figure}

% \hl{Note that details of the regression learning, e.g., the loss function and hyperparameters, are not reported here due to space limitations.}
\hl{Figure~\mbox{\ref{DLME_RE_MAE}}} summarizes the estimation performance across the prosumers using a violin plot of \ac{NAE}. The violin plot (grey) indicates that most of the probability density lies below \hl{0.62\%}, suggesting that most estimates are close to their true values. The overlaid box plot (blue) shows a median error of \hl{0.14\%} and an interquartile range of \hl{0.03-0.62\%}. The results indicate that the \ac{DLME} estimates are sufficiently accurate for real-time market applications. Remaining errors stem mainly from noise in historical dispatch data and from unmodeled unit commitment decisions, reflecting a trade-off between accuracy and computational efficiency.

\subsection{Emission-Aware Performance Evaluation}\label{sec:performance}

In this subsection, four cases are constructed to evaluate and benchmark the performance of the proposed emission-aware transactive market, as follows:

\begin{itemize}
\item Case 1: Baseline without ex-ante carbon guidance.
\item Case 2: Pointwise \ac{DLME}-based operation.
\item Case 3: Trade-integrated \ac{DLME}-based operation.
\item Case 4: System-integrated \ac{DLME}-based operation.
\end{itemize}

\begin{figure}[pos=t]
    \centering
\includegraphics[width=0.95\linewidth]{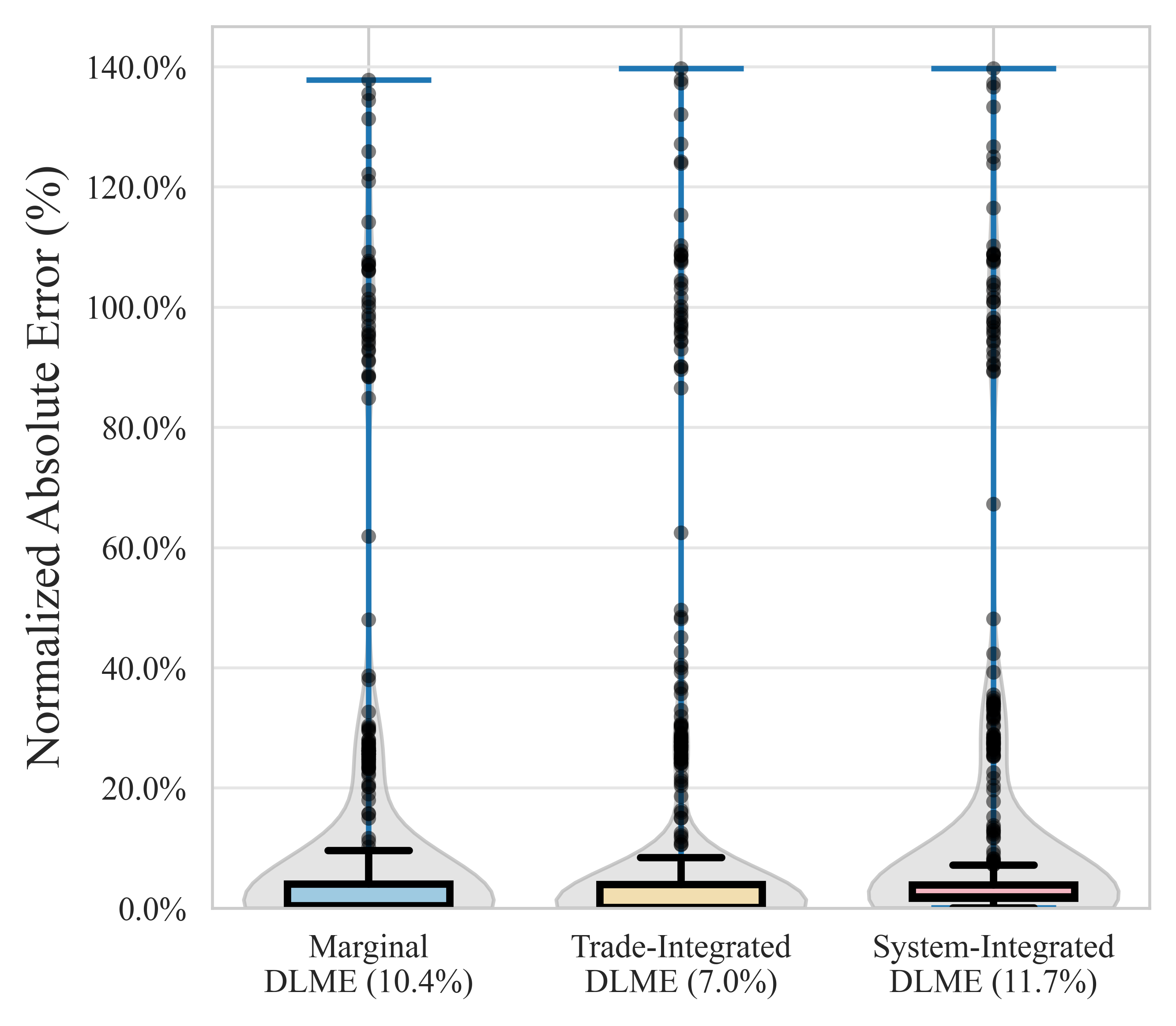} % adjust the width as necessary
    \caption{\hl{Emission error for the \mbox{\ac{DLME}}-based emission estimates against \mbox{\ac{CEF}} accounting, normalized by the mean absolute emission intensity.}}
    \label{DLME_MAE}
\end{figure}

\begin{figure}[pos=t]
    \centering
\includegraphics[width=0.47\textwidth]{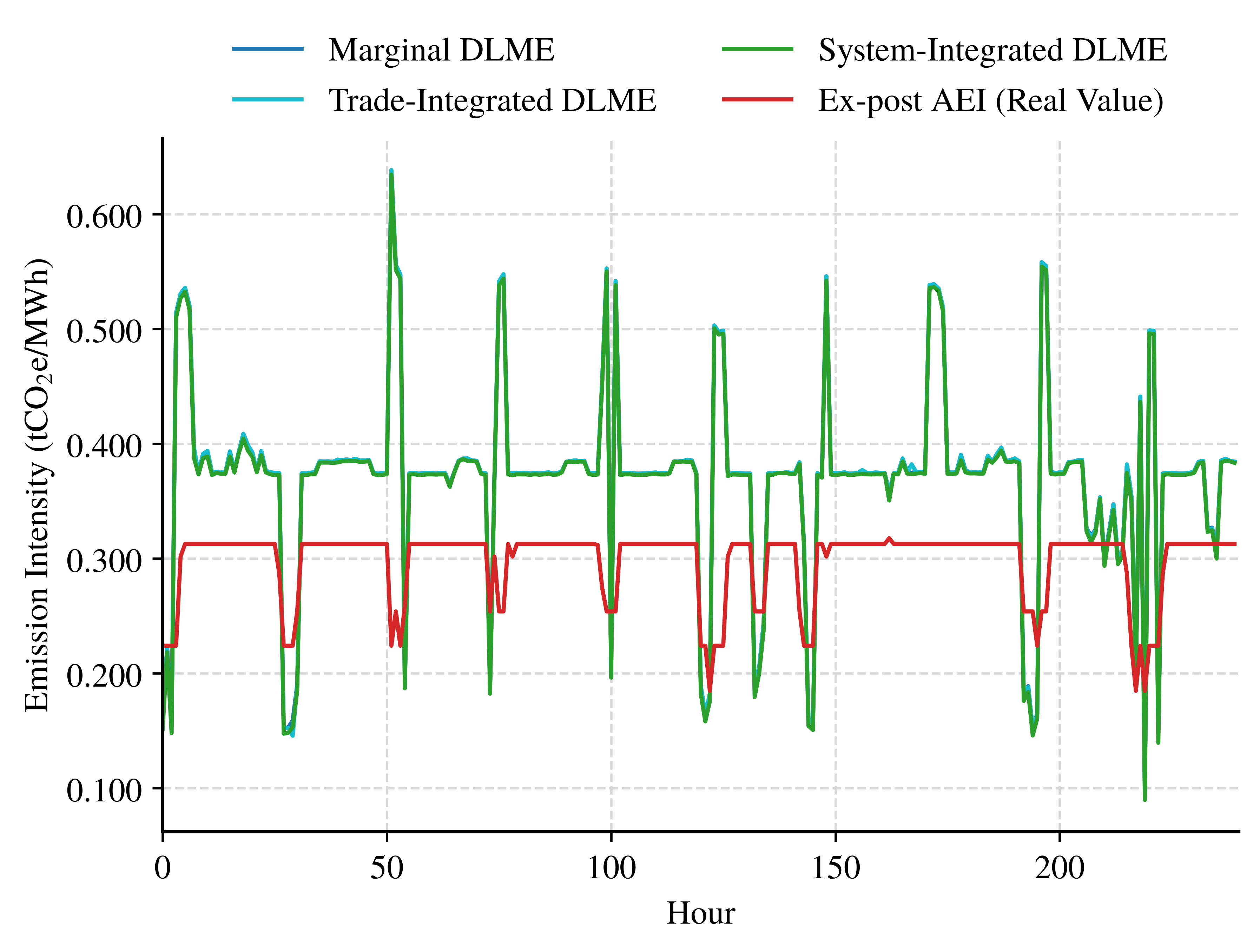} % adjust the width as necessary
    \caption{\hl{\mbox{\ac{DLME}}-based emission estimates vs. ex-post \mbox{\ac{AEI}}.}}
    \label{DLME_Hour}
\end{figure}

Figure \ref{DLME_MAE} compares the \ac{NAE} of the three \ac{DLME}-based emission estimates in Cases 2-4 against the ex-post \ac{AEI}. The pointwise \ac{DLME} exhibits \hl{a mean error of about 10.4\%} with large dispersion and outliers \hl{exceeding 100\%}. This is primarily due to its reliance on instantaneous marginal emission rates, which change abruptly when dispatch switches between low- and high-emission units, causing small trade variations to produce large estimation errors. The trade-integrated \ac{DLME} reduces the mean error to about \hl{7.0\%} by capturing the cumulative effect of non-marginal adjustments by averaging emissions over the finite trade range rather than relying on a single marginal point. The system-integrated \ac{DLME} \hl{shows the largest mean error of about 11.7\%.} Overall, the observed accuracy hierarchy reflects how each method handles nonlinear marginal emissions and generator switching. \hl{Note that a lower estimation error does not necessarily translate into better market outcomes, as shown later in Table~\mbox{\ref{Non_Ite_Results}}.}

Figure \ref{DLME_Hour} compares the temporal behaviour of the three \ac{DLME}-based emission estimates against the ex-post \ac{AEI}\hl{ over the first 10 market days}. All methods track the general trend of the true \ac{AEI}, indicating that the \ac{DLME}-based signals capture the underlying dynamics of emission variation. Emission peaks correspond to periods of high load when carbon-intensive units are operating at a marginal level. However, \hl{all three methods generally overestimate} \ac{AEI}, especially during peak hours, because \hl{they reflect} the marginal emission rate of the highest-emitting generator, leading to an overly aggressive signal. \hl{The three estimates remain close to each other throughout the horizon.} \hl{Note that some intervals have no trade under congestion, and the trade-integrated estimate is undefined without a trade. Hence, Fig.~\mbox{\ref{DLME_MAE}} includes only intervals with trades, whereas Fig.~\mbox{\ref{DLME_Hour}} shows all hours of the first 10 market days, averaged over the \mbox{\ac{GT}}-nodes, to show the temporal trend. Thus, their error levels are not directly comparable.}

% \begin{table*}[!t]
% \renewcommand{\arraystretch}{1.3}
% \caption{\hl{Solution quality comparison between Cases 1-4. Values in brackets show the change relative to Case 1 under the same carbon price.}}
% \centering
% \begin{tabular}{|>{\centering\arraybackslash}p{2.6cm}|>{\centering\arraybackslash}p{1.4cm}|>{\centering\arraybackslash}p{1.4cm}|>{\centering\arraybackslash}p{1.4cm}|>{\centering\arraybackslash}p{1.4cm}|>{\centering\arraybackslash}p{1.4cm}|>{\centering\arraybackslash}p{1.4cm}|>{\centering\arraybackslash}p{1.4cm}|>{\centering\arraybackslash}p{1.4cm}|}
% \hline
% Metric & Case 1 & Case 2 & Case 3 & Case 4 & Case 1 & Case 2 & Case 1 & Case 2\\
% \hline
% Carbon price (\$/tCO$_2$) & 80 & 80 & 80 & 80 & 160 & 160 & 240 & 240\\
% \hline
% Operation cost (\$) & 57,656 & 58,905\newline{\scriptsize(+2.17\%)} & 59,032\newline{\scriptsize(+2.39\%)} & 58,901\newline{\scriptsize(+2.16\%)} & 57,656 & 59,015\newline{\scriptsize(+2.36\%)} & 57,656 & 59,169\newline{\scriptsize(+2.62\%)} \\
% Emissions (tCO$_2$) & 495.14 & 479.34\newline{\scriptsize($-$3.19\%)} & 479.41\newline{\scriptsize($-$3.18\%)} & 479.23\newline{\scriptsize($-$3.21\%)} & 495.14 & 477.18\newline{\scriptsize($-$3.63\%)} & 495.14 & 475.71\newline{\scriptsize($-$3.92\%)} \\
% Total cost (\$) & 97,267 & 97,252\newline{\scriptsize($-$0.02\%)} & 97,385\newline{\scriptsize(+0.12\%)} & 97,240\newline{\scriptsize($-$0.03\%)} & 136,879 & 135,364\newline{\scriptsize($-$1.11\%)} & 176,490 & 173,340\newline{\scriptsize($-$1.78\%)} \\
% \hline
% \end{tabular}
% \label{Non_Ite_Results}
% \end{table*}

\begin{table}[!t]
\renewcommand{\arraystretch}{1.3}
\caption{\hl{Solution quality comparison between Cases 1-4.}}
\centering
\begin{tabular}{|>{\centering\arraybackslash}p{2.3cm}|>{\centering\arraybackslash}p{1.0cm}|>{\centering\arraybackslash}p{1.0cm}|>{\centering\arraybackslash}p{1.0cm}|>{\centering\arraybackslash}p{1.0cm}|}
\hline
Metric & Case 1 & Case 2 & Case 3 & Case 4\\
\hline
Operation cost (\$) & 57,656 & 58,905 & 59,032 & 58,901\\
Emissions (tCO$_2$) & 495.14 & 479.34 & 479.41 & 479.23\\
Total cost (\$) & 97,267 & 97,252 & 97,385 & 97,240\\
\hline
\end{tabular}
\label{Non_Ite_Results}
\end{table}

Table \ref{Non_Ite_Results} compares the baseline and three emission-aware cases in terms of operating cost, emissions, and total cost for the overall system. Case 1, without carbon guidance, yields the lowest operating cost (\hl{\$57,656}) but the highest emissions (\hl{495.14} tCO$_2$). Because dispatch decisions respond only to electricity prices, the buyers disproportionately purchase from low-cost, high-emission suppliers, resulting in \hl{a total cost of \$97,267} once emissions are valued. Case 2 introduces pointwise \ac{DLME}, increasing operating cost while reducing emissions by \hl{3.2\%, which slightly lowers the total cost to \$97,252}. Case 3 \hl{integrates} emissions over the traded quantity, achieving a \hl{3.2\% emission reduction, although its total cost rises slightly to \$97,385}. Case 4 delivers the lowest emissions and total cost\hl{, although only marginally, with a 3.2\% emission reduction and a total cost of \$97,240. Overall, the three methods achieve similar outcomes.} Thus, prosumers shift demand toward genuinely clean suppliers \hl{with almost no change in total cost}, demonstrating that \hl{\mbox{\ac{DLME}}-based} emission estimation supports environmentally consistent market outcomes. \hl{Note that, unlike Case 1, Cases 2-4 apply the carbon price to both grid purchases and bilateral trades; therefore, their emission reductions reflect the entire framework, not only the \mbox{\ac{DLME}}-based assessment.}

\hl{The total cost remains almost unchanged because the increase in operating cost is nearly offset by the decrease in emission cost; e.g., in Case 2, the operating cost increases by \$1,249, while the emission cost decreases by \$1,264. At \mbox{\$80/tCO$_2$}, the carbon cost of energy, i.e., about \$20/MWh for grid purchases (average \mbox{\ac{MEI}} of 0.248 \mbox{tCO$_2$}/MWh) and \$18-54/MWh for the \mbox{\ac{GT}} units, is comparable to the average wholesale price of about \$37/MWh and the \mbox{\ac{GT}} costs of \$4-34/MWh. For the sake of sensitivity analysis only, Case 2 is also solved with the carbon price doubled and tripled. Compared with Case 1 under the same price, its total cost decreases by 1.11\% and 1.78\%, and its emission reduction increases to 3.63\% and 3.92\%, respectively. Hence, the framework provides a tangible reduction in the carbon footprint, with a cost improvement ranging from marginal to tangible depending on the carbon price relative to the supplied cost of energy. Moreover, the \mbox{\ac{ESS}}/\mbox{\ac{PV}} prosumers benefit individually, as their total cost decreases by 5.7-10.8\% across Cases 2-4; however, this saving is largely offset by higher costs elsewhere in the system.}

\subsection{Computational Efficiency}\label{sec:computational-efficiency}

This subsection evaluates the computational performance of the proposed non-iterative \ac{DLME}-based emission assessment methods relative to their iterative counterparts. The iterative techniques follow a traditional market-clearing paradigm, in which the \ac{DSO} repeatedly solves a centralized \ac{OPF} to update actual emission signals until convergence. All cases are evaluated on the same system described in Section~\ref{sec:test-system}. The iterative cases are as follows:

\begin{itemize}
\item Case 5: Iterative method with actual pointwise \ac{DLME}.
\item Case 6: Iterative method with actual \ac{AEI}.
\end{itemize}

These are benchmarked against the proposed non-iterative methods, i.e., Cases 2 and 4, considering the total computation time, number of \ac{DSO} coordination iterations, emissions, and total cost. Results are summarized in Table \ref{Ite_Results}. Cases 2 and 5 apply estimated and actual pointwise \ac{DLME} signals for ex-ante carbon guidance, while Cases 4 and 6 use estimated and actual \ac{AEI} signals. The iterative methods require over \hl{1,600} minutes and \hl{an average of 37 to 43} coordination rounds \hl{per market day} with the \ac{DSO} to converge due to the repeated solution of the network-constrained \ac{OPF} and the recalculation of emission signals at each iteration. In contrast, the proposed non-iterative methods complete market clearing in under \hl{190} minutes with a single iteration. This efficiency gain is achieved by estimating \ac{DLME}-based emission factors offline from historical data and embedding them directly into prosumer optimization, thus eliminating iterative feedback between the market platform and the \ac{DSO}. Case 4 further reduces computational overhead by analytically incorporating emission estimation into the objective function, as described in Section~\ref{sec:emission-assessment}.

As can be seen in Table~\ref{Ite_Results}, the non-iterative methods achieve emission and cost outcomes close to those of their iterative counterparts. Case 2 exhibits emissions and total cost that are \hl{0.15\% and 0.23\% lower} than Case 5, respectively. Meanwhile, Case 4 shows increases of \hl{2.00\%} in emissions and \hl{0.42\%} in total cost compared to Case 6. Notably, Case 4 achieves \hl{lower emissions than} Case 5 (\hl{479.23 vs. 480.08} tCO$_2$), despite the latter using actual pointwise \ac{DLME} signals. This result indicates that the estimated signals can perform comparably to the actual pointwise \ac{DLME}. In contrast, pointwise \ac{DLME} signals fluctuate with generator switching and unit commitment, resulting in instability and misalignment with the realized portfolio emissions. Overall, the proposed non-iterative methods preserve high solution quality while avoiding the computational burden of repeated \ac{OPF} coordination, making them more scalable and practical for carbon-aware transactive market operations.

\begin{table}[!t]
\renewcommand{\arraystretch}{1.3}
\caption{\hl{Cases 2, 4, 5, and 6 computation costs and optimality.}}
\centering
\begin{tabular}{|>{\centering\arraybackslash}p{2.0cm}|>{\centering\arraybackslash}p{1.2cm}|>{\centering\arraybackslash}p{1.0cm}|>{\centering\arraybackslash}p{1.0cm}|>{\centering\arraybackslash}p{1.2cm}|}
\hline
Metric & Case 2 & Case 4 & Case 5 & Case 6\\
\hline
Total runtime (min) & 185 & 158 & 1,603 & 1,922\\
Iterations with \ac{DSO} & 1 & 1 & 43 & 37\\
Emissions (tCO$_2$) & 479.34 & 479.23 & 480.08 & 469.82\\
Total cost (\$) & 97,252 & 97,240 & 97,471 & 96,837\\
\hline
\end{tabular}
\label{Ite_Results}
\end{table}

\subsection{Limitations and Future Directions}\label{sec:limitations}

The data-driven \ac{DLME} estimation \hl{takes the market-dependent features at interval \mbox{$t$}, i.e., the local \mbox{\ac{GT}} dispatch, branch flow, substation import, and maximum line loading, from the baseline day-ahead \mbox{\ac{OPF}}, as their actual values are unknown before market clearing. Thus, its accuracy is lower in congested hours, where the market outcome may deviate from the baseline dispatch and fewer training samples are available.} Note that the resulting impact is primarily on the magnitude of \ac{DLME} error rather than the proposed \ac{TEM} structure. In other words, the main contribution of this paper, i.e., a transactive market framework with explicit emission monetization, is independent of the \ac{DLME} estimator, as evidenced by the \hl{lower emissions of Case 5 and Case 6} relative to Case 1.  \hl{Moreover, the \mbox{\ac{DSO}} check uses relaxed line limits, under which no network violations or trade adjustments occurred in any case. Thus, congestion is captured in the \mbox{\ac{DLME}} labels but not in market clearing. Future work may include network constraints in market clearing.}

Direct comparison with existing carbon-aware \ac{TEM} frameworks is not included, as the adopted carbon accounting mechanism, based on the authors' prior work \cite{yao2026}, represents a fundamental departure from similar works; no existing methods explicitly track system-level residual demand to derive marginal emission intensity based on load-following units. As a result, meaningful one-to-one numerical benchmarking is currently infeasible. Moreover, this work assumes that prosumer-level transactive decisions do not significantly influence transmission-level market dynamics or wholesale marginal emission signals. In practice, large-scale coordination of \ac{DER}s may affect system dispatch, market prices, and the marginal generating units. Incorporating feedback between distribution-level trading and upstream market responses remains an important direction for future work.

\section{Conclusion}\label{sec:conclusion}

This paper proposes an emission-aware \ac{TEM} framework that enables prosumers to explicitly account for and internalize the emission consequences of prospective bilateral trades in real time. This carbon accountability is achieved through explicit \ac{MEI} calculation that tracks system-level residual demand and load-following generation units. The proposed market design embeds the \ac{MEI} footprint into prosumers’ decision-making by integrating emission-based costs into their trading optimization. To support tractable and scalable implementation, a data-driven \ac{DLME} model is developed using historical dispatch data to approximate locational emission sensitivities under varying system and nodal operating conditions. Numerical results demonstrate that the proposed emission-aware \ac{TEM} reduces \hl{system-wide emissions relative to the baseline, with a total-cost improvement that depends on the carbon price relative to the supplied cost of energy}. \hl{Unlike dual emission-cost optimization frameworks that rely on arbitrary weighting coefficients, the proposed framework prices emissions at an actual carbon price, so the trade-off between operating and emission costs is explicitly quantified in monetary terms.} By enabling prosumers to evaluate cumulative emission externalities locally, the framework eliminates the need for repeated centralized \ac{OPF} updates. Consequently, the proposed non-iterative formulations reduce computation time by \hl{88-92\%} while \hl{keeping emissions and total cost within 2.0\% and 0.4\% of the iterative benchmarks, respectively}. \hl{Moreover, under the three proposed methods, the \mbox{\ac{ESS}}/\mbox{\ac{PV}} prosumers improve their net revenue, as their individual total costs decrease by 5.7-10.8\% relative to the baseline. Among these methods, the trade-integrated \mbox{\ac{DLME}} shows the lowest estimation error.}

% Use the style of numbering in square brackets.
% If nothing is used, default style will be taken.
%\begin{enumerate}[a)]
%\item 
%\item 
%\item 
%\end{enumerate}  

%\begin{itemize}
%\item 
%\item 
%\item 
%\end{itemize}  

%\begin{description}
%\item[]
%\item[] 
%\item[] 
%\end{description}  

% \clearpage %%Remove this from your manuscript

% % Figure
% \begin{figure}%[]
%   \centering
% %    \includegraphics{}
%     \caption{}\label{fig1}
% \end{figure}

% \begin{table}%[]
% \begin{tabular*}{\tblwidth}{@{}LL@{}}
% \toprule
% \midrule
%  & \\
%  & \\
%  & \\
%  & \\
% \bottomrule
% \end{tabular*}
% \end{table}

% Uncomment and use as the case may be
%\begin{theorem} 
%\end{theorem}

% Uncomment and use as the case may be
%\begin{lemma} 
%\end{lemma}


% \section{}\label{}

\printcredits

%\bibliographystyle{cas-model2-names}
\bibliographystyle{elsarticle-num}

\bibliography{bibliography}



\end{document}